\documentclass[11pt]{article}
\usepackage{fullpage}
\usepackage{parskip}
\usepackage{amsmath,amssymb,amsthm}
\usepackage{enumitem}
\usepackage{todonotes}
\usepackage{comment}

\usepackage[ruled,noend,linesnumbered]{algorithm2e}
\usepackage[dvipsnames]{xcolor}
\usepackage[colorlinks,linktocpage,linkcolor=ForestGreen,citecolor=ForestGreen,urlcolor=blue]{hyperref}
\usepackage{cleveref}
\usepackage{caption}
\newtheorem{theorem}{Theorem}[section]
\newtheorem{lemma}[theorem]{Lemma}

\newtheorem{definition}[theorem]{Definition}
\newtheorem{fact}[theorem]{Fact}
\newtheorem{remark}[theorem]{Remark}
\crefname{fact}{fact}{facts}
\Crefname{fact}{Fact}{Facts}

\newcommand{\mprobst}[1]{\todo[inline, color=olive]{Max: #1}}

\title{Deterministic Gomory-Hu Trees\\ in Polylog Maxflows}

\author{
    Maximilian Probst Gutenberg\thanks{The research leading to these results has received funding from the starting grant “A New Paradigm for Flow and Cut Algorithms” (no. TMSGI2 218022).} \\
    ETH Zurich \\
    \footnotesize{\texttt{maximilian.probst@inf.ethz.ch}}
    \and
    Weixuan Yuan\footnotemark[1] \\
    ETH Zurich \\
    \footnotesize{\texttt{weixuan.yuan@inf.ethz.ch}}
}
\date{}

\begin{document}
\maketitle

\begin{abstract}
Given an $m$-edge undirected graph $G=(V,E,w)$ with weights $w$ polynomially bounded in $m$, we give a deterministic algorithm that constructs a Gomory-Hu tree $T$ preserving pairwise mincuts in total time $\tilde{O}(T_{\mathrm{MF}}(m))$ where $T_{\mathrm{MF}}(m)$ is the time to compute a maxflow in an $m$-edge network with polynomially-bounded capacities.\footnote{In this article, for an input graph $G=(V,E,w)$, we define $n := |V|, m := |E|$. We use $\tilde{O}$-notation to suppress polylogarithmic factors in $m$. We assume that $T_{MF}(m) = \Omega(m)$ since it needs to read its input. } Two novel tools drive our reduction: we show that vertices can be embedded into a line such that any almost-mincut is described by $\tilde{O}(1)$ consecutive intervals of this line; and we give a novel way to construct guide trees, the central object in previous reductions, via a simple
multiplicative weights update algorithm.
\end{abstract}

\section{Introduction}
\label{sec:introduction}

Given an undirected, weighted graph $G=(V,E,w)$, a central question in algorithmic graph theory is to compute the pairwise $(s,t)$-mincuts of $G$. Already in 1961, Gomory and Hu \cite{gomory1961multi} discovered a succinct representation of these mincuts: a \emph{Gomory-Hu} tree $T$ over the vertex set $V$ is a weighted tree such that for every pair of vertices $s,t \in V$, the $(s,t)$-mincut value in $G$ coincides with the value in $T$. Since the $(s,t)$-mincut value in a tree corresponds to the smallest weight $w(e)$ of an edge $e$ on the $st$-path in $T$, this value can be queried efficiently using standard tree data structures \cite{sleator1983dynamic}. We further require that the fundamental cut of $T$ induced by any such edge $e$ be an $(s,t)$-mincut in $G$. 

The question of algorithmic efficiency for computing a Gomory-Hu tree has always been central; in fact, its initial construction \cite{gomory1961multi} immediately yielded a way to reduce the problem to solving $O(n)$ maxflow problems on the graphs of size at most $m$, vastly improving over the naive ${n \choose 2}$ solves required to evaluate the $(s,t)$-mincut for each $st$-pair explicitly. In recent years, a breakthrough by Abboud et~al.~\cite{AbboudKT21a}, and many subsequent improvements \cite{li2021nearly, abboud2021apmf, zhang2021gomory, abboud2022breaking}, have culminated in an algorithm \cite{abboud2023all} that requires $\tilde{O}(m) + n^{1+o(1)}$ time and reduces to solve maxflow on instances of total size $\tilde{O}(m)$, yielding total time $m^{1+o(1)}$ via the best-known maxflow algorithms \cite{chen2022maximum, vandenbrand2023deterministic}. A deterministic algorithm to construct Gomory-Hu trees was given in \cite{abboud2025deterministic} requiring $m^{1+o(1)}$ time. 

\paragraph{Our Result.} In this article, we give the first near-optimal reduction. Further, our reduction to maxflow is also deterministic. 

\begin{theorem}
Given an $m$-edge undirected graph $G=(V,E,w)$ with weights $w$ polynomially bounded in $m$, we give a deterministic algorithm that constructs a Gomory-Hu tree $T$ preserving pairwise mincuts in total time $\tilde{O}(T_{\mathrm{MF}}(m))$ where $T_{\mathrm{MF}}(m)$ is the time to compute a maxflow in an $m$-edge network with polynomially-bounded capacities.\footnote{Our techniques extend to graphs with arbitrarily large integer weights in $[1, W]$ for some $W$, incurring only an additional $\text{polylog}(W)$ dependency in both runtime and size of the maxflow instances.}   
\end{theorem}
\begin{remark}
Our reduction also parallelizes well, it can be observed rather straightforwardly that it reduces to $\tilde{O}(D_{MF}(m))$ depth where $D_{MF}(m)$ is the depth requires by a maxflow solver for an instance of size $m$, while retaining the guarantees on the work.  
\end{remark}

Given the recent $\tilde{O}(m)$ time randomized maxflow solver with $\tilde{O}(\sqrt{n})$ depth that was recently claimed\footnote{See \url{https://github.com/gzoeck/graphLLM/}, or for a solver with the claimed runtime but without the low-depth guarantee.}, but remains unpublished as of now, these bounds would translate into a near-linear time algorithm to construct Gomory-Hu trees with $\tilde{O}(\sqrt{n})$ depth. Given that the best deterministic maxflow solver at the current time requires $m^{1+o(1)}$ time, this also remains the best bound for the best deterministic Gomory-Hu construction.

Our reduction also introduces novel tools that might be of independent interest. Most interesting are the following two tools:
\begin{enumerate}
 \item \textbf{Embedding near-mincuts into a line.}
    We deterministically compute a single ordering of any vertex subset $U \subseteq V$
    such that for every cut $S$ in $G$ of value at most
    $2\lambda_G(U)$, the terminals in $S$ form a union
    of $\tilde{O}(1)$ intervals in this ordering.
    Thus, if we keep every other terminal, we retain half
    the terminals in $S$, up to an additive error of
    $\tilde{O}(1)$, simultaneously for all such cuts.
    We use this observation to find a balanced pivot in
    the Gomory-Hu tree construction.

    \item \textbf{From a line to guide trees.}
    If we view this ordering as a path, every such cut
    crosses only $\tilde{O}(1)$ path edges.
    For our single-source mincut algorithm, however, we
    need this number to be constant.
    We deterministically construct $\tilde{O}(1)$ trees
    on $U$ such that every cut of value at most
    $1.1\lambda_G(U)$ crosses at most two edges of some
    tree in the collection.
    The key observation is that the terminal pairs
    separated by any such cut can be partitioned into
    $\tilde{O}(1)$ products of intervals.
    Our multiplicative weights algorithm thus assigns
    weights to products of intervals and never needs to
    enumerate the cuts.

\end{enumerate}

Our first tool can be viewed as a generalization of a key
structural insight underlying recent deterministic global
mincut algorithms~\cite{li2021deterministic,
henzinger2024deterministic}, which construct a hierarchical
partition of the vertex set such that every (almost-)minimum cut can
be expressed as the symmetric difference of a small number
of clusters in the hierarchy. Indeed, considering the hierarchy of dyadic intervals
induced by our line embedding, we recover this guarantee in a stronger form: every (almost-)mincut can be expressed as the disjoint union of $\tilde{O}(1)$ such intervals. Our embedding further extends this approach to Steiner cuts, which is essential for our reduction.

We give an overview of the full reduction and the key ideas behind these two novel tools in \Cref{sec:overview}. 

\paragraph{Related Work.}
Constructing a Gomory-Hu tree generalizes both the $(s,t)$-mincut problem, the dual of the $(s,t)$-maxflow problem, and the global mincut problem. Both problems have a rich history. For the former, a recent line of work has led to algorithms that compute an $(s,t)$-maxflow in almost-linear time $m^{1+o(1)}$~\cite{chen2022maximum,vandenbrand2023deterministic}.
Subsequent work extended these techniques to solve thresholded min-cost flow in almost-linear total time in both incremental~\cite{chen2024almost} and decremental~\cite{van2024almost} graphs.
We refer the reader to~\cite{chen2022maximum} for a more detailed discussion of earlier work on maxflow.
As discussed above, a randomized algorithm with expected time $\tilde{O}(m)$ and $\tilde{O}(\sqrt{n})$ depth was announced recently, but the proof is currently unpublished.

In the global mincut problem, the task is to compute a cut of minimum weight in $G$.
Karger~\cite{karger2000minimum} gave a randomized near-linear time algorithm for weighted graphs.
Kawarabayashi and Thorup~\cite{kawarabayashi2015deterministic} gave the first deterministic near-linear time algorithm for simple graphs.
For weighted graphs, Li and Panigrahi~\cite{li2020deterministic} gave a deterministic reduction to polylogarithmically many maxflow computations.
Li~\cite{li2021deterministic} subsequently gave a deterministic almost-linear time algorithm, and Henzinger et~al.~\cite{henzinger2024deterministic} improved the runtime to near-linear.
We refer the reader to~\cite{henzinger2024deterministic} for a more detailed overview.

Finally, a cactus representation of all global mincuts~\cite{dinitz1976structure} can be constructed
in randomized near-linear
time~\cite{karger2009cactus,he2024derandomize} or deterministic almost-linear time~\cite{he2024derandomize},
while the more general problem of constructing a Steiner
cactus admits a randomized reduction to
polylogarithmically many maxflow
computations~\cite{he2024isolating}.

\section{Preliminaries}

\subsection{Notation}
\label{sec:notation}

\paragraph{Graphs and cuts.}
Let $G=(V,E,w)$ be an undirected graph with positive integer edge weights. We write $n=|V|$, $m=|E|$ and $W=\max_{e\in E} w(e)$. 
For a cut $\emptyset \subsetneq S\subsetneq V$, we denote its boundary by $\partial_G(S)$, i.e., the set of edges with exactly one endpoint in $S$, and denote its cut value by $\delta_G(S)=\sum_{e\in\partial_G(S)}w(e)$.
For a tree $T$ on a subset of $V$, we write $\partial_T(S)$ for $\partial_T(S\cap V(T))$. Thus $|\partial_T(S)|$ counts the edges of $T$ crossing the cut. We say $S$ is \textbf{$k$-respected} by $T$, or $T$ \textbf{$k$-respects} $S$, if $|\partial_T(S)|\leq k$. We say a cut $S$ crosses a vertex set $U$ if both $U\cap S$ and $U\setminus S$ are non-empty.

\paragraph{Mincuts.}
For disjoint vertex sets $A,B$, we say a cut $S$ is an $(A,B)$-cut if $A\subseteq S$ and $B\cap S=\emptyset$.
We write $\lambda_G(A,B)$ for the minimum value of an $(A,B)$-cut, and call an $(A,B)$-cut attaining this value an $(A,B)$-mincut.
By submodularity, the intersection of two $(A,B)$-mincuts is again an $(A,B)$-mincut. Hence a unique $(A,B)$-mincut is contained in all others. We call it the \textbf{minimal} $(A,B)$-mincut and denote it by $M_G(A,B)$.

For a terminal set $U$, a pivot $r\in U$ and $t\in U\setminus\{r\}$, let $M_t=M_G(t,r)$ and $a_t=|M_t\cap U|$. A standard fact is now that the cuts $M_t$ form a laminar family.

\begin{lemma}\label[lemma]{lma:rooted-laminar}
The sets $\{M_t:t\in U\setminus\{r\}\}$ are laminar. Moreover, if $x\in M_t\cap U$, then $M_x\subseteq M_t$. Consequently, $M_x\subsetneq M_t$ implies $a_x<a_t$.
\end{lemma}

For $U\subseteq V$ with at least 2 vertices, we write $\lambda_G(U)$ for the minimum value of a cut crossing $U$. Equivalently, $\lambda_G(U)=\min_{s,t\in U,\,s\ne t}\lambda_G(s,t) = \min_{t\in U,\,t\ne r}\lambda_G(r,t)$, for any fixed vertex $r\in U$. 

\paragraph{Connected components.}
For distinct vertices $x,y,z$, every $(x,z)$-cut separates $y$ from either $x$ or $z$. Hence
\begin{equation}\label{eq:cut-transitivity}
    \lambda_G(x,z)\geq\min\{\lambda_G(x,y),\lambda_G(y,z)\}.
\end{equation}
For a positive integer $\tau$, we say that two vertices $x,y\in V$ are $\tau$-connected if $\lambda_G(x,y) \geq \tau$. $\tau$-connectivity is an equivalence relation and we call the classes $C_1, C_2, \ldots, C_k$ that partition the vertex set, the $\tau$-connected components of $G$. For a vertex $v$ and a threshold $\tau$, we write $C_\tau(v)=\{v\}\cup\{x\in V\setminus\{v\}:\lambda_G(v,x)\geq\tau\}$ to denote the $\tau$-connected component containing $v$.

\paragraph{Contractions.}
For $S\subseteq V$, we denote by $G/S$ the graph obtained by contracting $S$. For a family $\mathcal S$ of pairwise disjoint vertex sets, $G/\mathcal S$ denotes the graph obtained by contracting each set in $\mathcal S$. After a contraction, we remove self-loops and merge parallel edges, summing their weights.

\paragraph{Orderings.}
An ordering of a set $U$ is a sequence $\pi=(u_1,\dots,u_k)$ containing every element of $U$ exactly once. An \textbf{interval} of $\pi$ is a set $\{u_i,u_{i+1},\dots,u_j\}$ for some $i\leq j$. We also view $\pi$ as the path $u_1u_2\cdots u_k$, so that $|\partial_\pi(S)|$ counts the edges $u_iu_{i+1}$ crossing a cut $S$.

\subsection{Tools}
\label{sec:tools}

\paragraph{Isolating cuts.}
Given disjoint sets of terminals, we often need to separate each set from all the others. The following lemma of Li and Panigrahi~\cite{li2020deterministic} allows us to compute all these cuts at once.

\begin{lemma}[Isolating Cuts]\label{lma:isoCuts}
There is an algorithm $\textsc{ComputeIsolatingCuts}(G,\mathcal{U})$ that takes as input a graph $G=(V,E,w)$ and a collection $\mathcal{U}$ of disjoint terminal sets $U_1,U_2,\ldots,U_h\subseteq V$. The algorithm computes a collection of disjoint cuts $S_1,S_2,\ldots,S_h$ in deterministic $\tilde{O}(T_{\mathrm{MF}}(m))$ time, where $S_i$ is the minimal $(U_i,\cup_{j\neq i}U_j)$-mincut for $i= 1,\dots, h$.
\end{lemma}

\paragraph{Hit-and-miss family.}
To apply the isolating cuts lemma, we will need to single out a terminal from an unknown set of polylogarithmic size. We use the following special case of Theorem~3.1 in~\cite{cs2024deterministic}.

\begin{lemma}[Hit-and-Miss Family]\label{lma:hitAndMiss}
For any set $X$ of $N$ elements and any positive integer $a=\tilde{O}(1)$, there is an algorithm $\textsc{ConstructHitAndMissFamily}(X,a)$ that constructs in deterministic time $\tilde{O}(N)$ a family $\mathcal{F}$ of $\tilde{O}(1)$ subsets of $X$ such that for any $A\subseteq X$ with $|A|\leq a$ and any $y\in X\setminus A$, there is some $F\in\mathcal{F}$ with $y\in F$ and $F\cap A=\emptyset$.
\end{lemma}

\section{Overview}
\label{sec:overview}

We give an overview of our approach and the ideas behind each component of our algorithm.
The high-level idea comes from the recent line of work on Gomory-Hu trees \cite{abboud2021apmf, zhang2021gomory, li2021nearly, abboud2022breaking,abboud2023all,abboud2025deterministic}: instead of recursing along an arbitrary $(s,t)$-mincut as in the classic Gomory-Hu construction \cite{gomory1961multi}, we find a collection of disjoint $(t,r)$-mincuts $\{S_i\}$ for some fixed $r$ such that $V\setminus\bigcup_i S_i$ and each $S_i$ have at most $(1-1/\operatorname{polylog}(n))|V|$ vertices.
Recursing on such a balanced decomposition then gives a recursion depth of $\tilde{O}(1)$.

As in prior work, we split the algorithm into two main steps:
\begin{enumerate}
    \item A fast algorithm for single-source mincuts (SSMC), which computes $\lambda(s,t)$ for a fixed source $s$ and every $t$.
    \item Given SSMC, an algorithm to find a good pivot $r$ and a balanced decomposition into $(t,r)$-mincuts.
\end{enumerate}

In~\cite{abboud2023all, abboud2025deterministic}, both steps have a subpolynomial overhead when reducing to maxflow.
Its first step requires a construction of $n^{o(1)}$ trees and processes each tree in $\tilde{O}(T_{\mathrm{MF}}(m))$ time, and its second step uses expander decomposition, leading to $n^{o(1)}$ factors in both overhead and the number of calls to SSMC.
In this paper, we use the line embedding formally stated in~\Cref{sec:line-embedding} to reduce both numbers to $\tilde{O}(1)$, giving a near-linear reduction to maxflow with a near-linear overhead.

\subsection{Embedding near-mincuts into a line}
\label{sec:line-embedding}

We start by presenting our main technical tool: a line embedding preserving almost-mincuts. As it turns out that line embeddings can be obtained rather immediately, we then give the full proof.

\begin{theorem}[Line Embedding]
\label{thm:lineEmbedding}
Given a graph $G=(V,E,w)$, a set of terminals $U\subseteq V$, and an integer $1\leq b\leq\lambda(U)$, we can compute an ordering $\pi$ of $U$ in deterministic time $\tilde{O}(T_{\mathrm{MF}}(m))$ such that for every cut $S$ with $\delta(S)\leq 2b$, the set $U\cap S$ is a union of at most $Q$ intervals of $\pi$, where $Q=\tilde{O}(1)$.
\end{theorem}

We use the terminal-strong decomposition from \cite{ding2024deterministic}, which can be viewed as a relaxation of expander decomposition with vertex demands $\mathbf{1}_U$.
In expander decomposition, for any cut crossing a cluster, we can use the cut value inside the cluster to upper bound the number of terminals cut off.
For terminal-strong decomposition, we only require this property for near-minimum cuts crossing the cluster.
As we only care about such cuts, this is sufficient for our purpose.

\begin{lemma}[Terminal-Strong Decomposition]\label{lma:terminalDecomp}
Given a graph $G=(V,E,w)$, a set of terminals $U\subseteq V$, and a parameter $\Delta>0$, $\textsc{TerminalDecomp}(G,U,\Delta)$ computes in deterministic time $\tilde{O}(T_{\mathrm{MF}}(m))$ a partition $\mathcal{C}$ of $V$ such that, for some $s=\tilde{O}(1)$,
\begin{enumerate}
    \item the total weight of inter-cluster edges is at most $\Delta|U|/8$;
    \item for any $C\in\mathcal{C}$ and any cut $S$ crossing $U\cap C$ with $\delta(S)\leq\Delta$, we have $\min\{|U\cap C\cap S|,|(U\cap C)\setminus S|\}\leq s$ and $\delta_{G[C]}(S\cap C)\geq\Delta/s$.
\end{enumerate}
\end{lemma}

The algorithm repeatedly applies the terminal-strong decomposition, connects the active terminals in each cluster to form a path, and obtains the new terminal set by taking one terminal per path.
By construction, the paths form a tree that crosses each such cut at most $\tilde{O}(1)$ times. Hence the DFS order of the tree gives the desired ordering of terminals.

\begin{algorithm}[H]
\caption{$\textsc{LineEmbedding}(G,U,b)$}
\label{alg:lineEmbedding}
$A\gets U$; $T\gets(U,\emptyset)$.\\
\While{$|A|>1$}{
    $\mathcal{C}\gets\textsc{TerminalDecomp}(G,A,2b)$; $A'\gets\emptyset$.\\
    \ForEach{$C\in\mathcal{C}$ where $A\cap C\neq\emptyset$}{
        Add to $T$ the edges of an arbitrary path with vertex set $A\cap C$.\\
        Add an arbitrary vertex in $A\cap C$ to $A'$.
    }
    $A\gets A'$.
}
\Return the first-visit order $\pi$ of $\text{DFS}(T)$.
\end{algorithm}

\begin{proof}[Proof of \Cref{thm:lineEmbedding}]
By construction, $T$ is a tree when the algorithm terminates.
Fix a cut $S$ with $\delta(S)\leq 2b$.
Let $s=\tilde{O}(1)$ bound the parameter in \Cref{lma:terminalDecomp} over all rounds.
We will show that
\begin{enumerate}[label=(\alph*)]
    \item each iteration at least halves $|A|$;
    \item in each iteration, $S$ crosses $A\cap C$ for at most $s$ clusters $C$;
    \item for each such cluster $C$, the path with vertex set $A\cap C$ contributes at most $2s$ edges to $\partial_T(S)$.
\end{enumerate}
It immediately follows that $|\partial_T(S)| =O(s^2\log |U|)=\tilde{O}(1)$.
Whenever the DFS first-visit order switches sides of $S$, the search traverses a tree edge crossing $S$ between the two visits.
Since DFS traverses each tree edge twice, $|\partial_\pi(S)|\leq 2|\partial_T(S)|$, so $U\cap S$ is a union of $\tilde{O}(1)$ intervals of $\pi$.
We now prove the three claims.

\begin{enumerate}[label=(\alph*)]
    \item Let $\mathcal{C}_A=\{C\in\mathcal{C}:A\cap C\neq\emptyset\}$, so $|A'|=|\mathcal{C}_A|$. The claim is clear when $|\mathcal{C}_A|=1$. When $|\mathcal{C}_A|>1$, every $C\in\mathcal{C}_A$ is a cut crossing $U$, so $\delta(C)\geq\lambda(U)\geq b$. Since every inter-cluster edge is in $\partial(C)$ for at most two clusters $C$, 
    Property 1 of \Cref{lma:terminalDecomp} gives
    \[
    b\cdot |A'|= b\cdot|\mathcal{C}_A|\leq\sum_{C\in\mathcal{C}_A}\delta(C)\leq 2\cdot\frac{2b|A|}{8}=\frac{b|A|}{2}.
    \]
    \item By Property 2 of \Cref{lma:terminalDecomp}, we have $\delta_{G[C]}(S\cap C)\geq 2b/s$ when $S$ crosses $A\cap C$, for any cluster $C$. 
    As the sets $\partial_{G[C]}(S\cap C)$ for different clusters are disjoint subsets of $\partial(S)$ and $\delta(S)\leq 2b$, there are at most $s$ such clusters.
    \item Each terminal has degree at most two on the path through $A\cap C$, so the number of path edges crossing $S$ is at most $2\min\{|A\cap C\cap S|,|(A\cap C)\setminus S|\}\leq 2s$.
\end{enumerate}
The additional work takes $O(n)$ time per round and $O(|U|)$ time for the final DFS, so the runtime follows from (a) and \Cref{lma:terminalDecomp}.
\end{proof}

\subsection{SSMC}
\label{sec:overview_SSMC}

We sketch how to solve SSMC in $\tilde{O}(T_{\mathrm{MF}}(m))$ time (\Cref{sec:ssmc}).
We first reduce SSMC to the following partial SSMC problem:
given a terminal set $U$, a number $b\leq \lambda(U)$ and a source $s\in U$, compute $\lambda(s,t)$ for all $t\in U\setminus\{s\}$ with $\lambda(s,t)\leq 1.1b$.
Starting with $U=V$ and $b=1$, repeatedly call partial SSMC, remove terminals with $\lambda(s,t)\leq 1.1 b$ from $U$ and increase $b$ by a factor of 1.1, until there are no remaining terminals. $O(\log n)$ iterations then suffice to recover full SSMC.

For simplicity, we may assume $b=\lambda(U)$ in the rest of this subsection.
Following \cite{abboud2023all,abboud2025deterministic}, we use \textbf{guide trees} to solve partial SSMC.
We seek a family $\mathcal T$ of $\tilde O(1)$ trees on $U$ such that every cut $S$ crossing $U$ with $\delta_G(S)\leq 1.1\lambda(U)$ is $2$-respected by some $T\in\mathcal T$.
For each $T$, we compute an upper bound $\tilde\lambda_T(t)$ on $\lambda(s,t)$ for every $t\in U\setminus\{s\}$, with equality whenever some $(s,t)$-mincut is $2$-respected by $T$.
Taking the minimum over $\mathcal T$ then solves partial SSMC.
Since a cut $2$-respected by $T$ crosses at most four edges of the DFS ordering of $T$, we can process $T$ by a simple divide-and-conquer algorithm on this ordering (\Cref{alg:partialSSMC}).
This simplifies the reduction to maxflow for this step in \cite[Section~5.1]{abboud2025deterministic}. In the rest of this subsection, we outline the construction of such a family of $\tilde O(1)$ guide trees, the most involved part of our paper.

\begin{figure}[htbp]
\centering
\begin{tikzpicture}[x=1.28cm,y=1cm,font=\small,
  crossing/.style={draw=red!75!black,dashed,line width=1.2pt},
  ordinary/.style={draw=black!80,line width=1pt}]
\foreach \y in {0,-1.55}{
  \foreach \a/\b/\col in {1/2/teal,3/4/orange,5/5/teal,6/8/orange}{
    \fill[\col!15,rounded corners=5pt] (\a-.32,\y-.31) rectangle (\b+.32,\y+.31);
  }
  \foreach \i in {1,3,6,7} \draw[ordinary] (\i,\y)--(\i+1,\y);
  \foreach \i in {2,5} \draw[crossing] (\i,\y)--(\i+1,\y);
}
\draw[crossing] (4,0)--(5,0);
\draw[teal!75!black,line width=1.5pt] (2,-1.55) .. controls (2.65,-.55) and (4.35,-.55) .. (5,-1.55);
\foreach \y in {0,-1.55}{
  \foreach \i in {1,...,8}
    \node[circle,draw,fill=white,inner sep=0pt,minimum size=13pt] at (\i,\y) {$\i$};
}
\foreach \x/\i/\side in {1.5/1/S,3.5/2/\bar S,5/3/S,7/4/\bar S}
  \node at (\x,.59) {$C_{\i}\subseteq \side$};
\node[anchor=east] at (.55,0) {$T$};
\node[anchor=east] at (.55,-1.55) {$T'$};
\node[anchor=west] at (8.45,0) {$3$ crossings};
\node[anchor=west] at (8.45,-1.55) {$2$ crossings};
\end{tikzpicture}
\caption{For $S=\{1,2,5\}$, the edge $\{2,5\}$ joins $C_1$ to $C_3$ without crossing $S$. Exchanging $\{4,5\}$ for $\{2,5\}$ reduces $|\partial_T(S)|$ from 3 to 2.}
\label{fig:wx-exchange}
\end{figure}
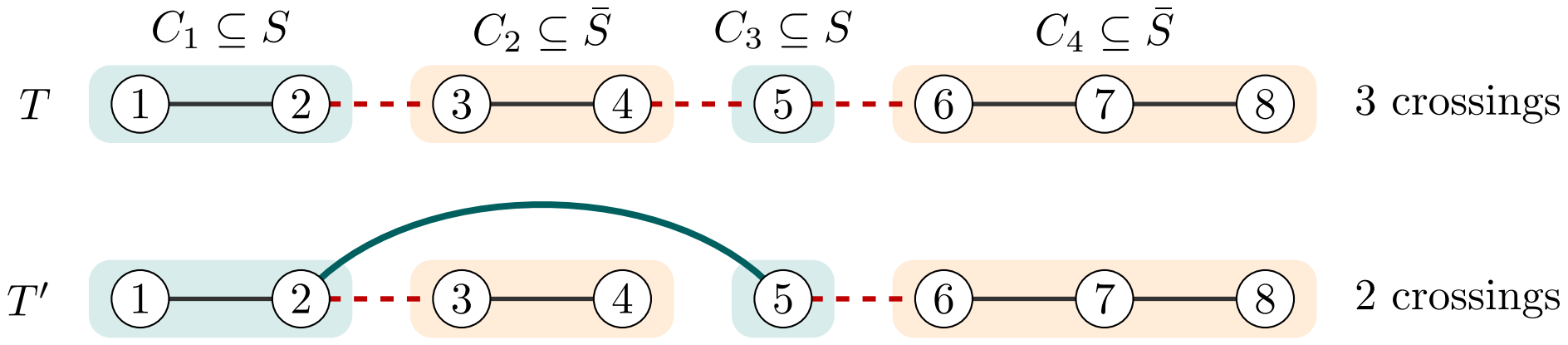

\paragraph{One cut.}
We start by looking at a toy example where we only care about one near-mincut. 
For simplicity, we first consider the case $U=V$. Let $\lambda$ be the mincut value of $G$, and call a cut of value at most $1.1\lambda$ a near-mincut.
Consider a spanning tree $T$ of $G$ and a near-mincut $S$ with $|\partial_T(S)|=3$.
To save one crossing, it suffices to find an edge of $G$ whose endpoints lie on the same side of $S$ but in different components of $T-\partial_T(S)$ (\Cref{fig:wx-exchange}). We can then add this edge to $T$ and remove one edge crossing $S$ in the newly formed cycle.
Three crossing edges split $T$ into four components, and edges between these components have total value at least 
$4\lambda/2=2\lambda > 1.1\lambda \geq \delta(S)$, so it's always possible to exchange one crossing edge with some inter-component edge which does not cross $S$.

More generally, consider $U\subseteq V$ and $\lambda:=\lambda(U)$, and call a cut crossing $U$ of value at most $1.1\lambda$ a near-mincut.
We want to modify a tree on $U$ (not necessarily a subgraph of $G$) with $|\partial_T(S)| = 3$ to save one crossing.
Note that the above idea and argument still work on some graph $H$ satisfying \begin{enumerate}
    \item $\delta_H(S\cap U)\leq 1.1\lambda$.
    \item Each connected component of $T-\partial_T(S)$ has a cut value at least $\lambda$ in $H$.
\end{enumerate}

Note that the four components are disjoint and thus trivially form a laminar family. It does suffices to preserve, up to a common scaling factor, the values of a given laminar family of terminal cuts for any such graph $H$. To this end, we prove the following theorem in \Cref{sec:vertexSparsifier} which slightly improves a similar construction from \cite{dinitz1976structure}.

\begin{theorem}[Vertex Sparsifier, see \cite{dinitz1976structure}, Section 3]
\label{thm:vertexSparsifier}
There is an algorithm $\textsc{VertexSparsifier}(G,U,\mathcal{L})$ that takes as input a graph $G=(V,E,w)$, a set of terminals $U\subseteq V$, and a laminar family $\mathcal{L}$ of subsets of $U$. The algorithm constructs in deterministic time $\tilde{O}(T_{\mathrm{MF}}(m))$ an integer-weighted graph $H=(U,E(H),w_H)$ with $\tilde{O}(m)$ edges such that $\delta_H(A)\leq 2\lambda_G(A,U\setminus A)$ for any $A\subseteq U$, with equality for every $A\in\mathcal{L}$.
\end{theorem}

\paragraph{Multiple cuts.}
We will generalize the above idea to the set of all near-mincuts $\mathcal{S}$. With a given tree on $U$, we would like to exchange some tree edges to "improve" it. However, in this case, saving a crossing for one cut may hurt another. 

We may consider the problem of minimizing the expectation of $|\partial_T(S)|$ under some distribution $p$ over the near-mincuts. For any possible edge $e = \{u,v\}$, where $u,v\in U$, define its length as $\ell(e)=\Pr_{S\sim p}(e\text{ crosses }S)=\sum_{S\in\mathcal{S}}p_S1_{e\text{ crosses }S}$. Then for any tree, its total length is exactly the expected crossing number w.r.t. $p$:
\[
\ell(T)=\sum_{e\in E(T)}\ell(e)=\sum_{S\in\mathcal{S}} p_S|\partial_T(S)|.
\]
And the problem reduces to minimizing the tree length.
Ideally, one may consider replacing long edges in $T$ by possible short edges. However, there are $\binom{|U|}{2}$ possible edges, making computing all edge lengths unaffordable. This motivates us to follow the idea of the one-cut case to construct a proper auxiliary graph $H$ on $U$ with $\tilde{O}(m)$ edges, and only exchange edges in $T$ with edges in $H$. With such an $H$, we can simply update $T$ by $T'=\textsc{MST}(T\cup H)$, w.r.t. $\ell$.

Let $T_{<t}$ be obtained from $T$ by deleting all edges of length at least $t$, and let $\mathcal L$ be the laminar family formed by all proper connected components of $T_{<t}$ over all $t>0$.
We generalize the desired properties of $H$ in the one-cut case as follows.
\begin{enumerate}
    \item $\delta_H(S\cap U)\leq 1.1\lambda$, for each $S\in \mathcal{S}$;
    \item $\delta_H(A)\geq \lambda$, for each $A\in \mathcal{L}$.
\end{enumerate}
We note that when $p_S=1$ for some $S$, the setting degenerates to one near-mincut case, and $\mathcal{L}$ becomes the collection of all connected components of $T-\partial_T(S)$. 
The existence of such an $H$ follows from \Cref{thm:vertexSparsifier}. We then upper bound $\ell(T')$ using these properties.

Suppose $T_{<t}$ has $k$ connected components, $r$ of which remain intact in $T'_{<t}$.
By Kruskal's algorithm, the connected components of $T'_{<t}$ are exactly those of $(T\cup H)_{<t}$.
Therefore, any edge in $H$ leaving any of these $r$ components has a length at least $t$ in $H$, so $\sum_{e\in E(H),\ell(e)\geq t}w_H(e)\geq r\lambda /2$. Moreover, $T'_{<t}$ has at most $r+(k-r)/2$ connected components. We then have \[
|\{e\in E(T'):\ell(e)\geq t\}|
\leq r+\frac{k-r}{2}-1
\leq \frac{k-1}{2}+\frac{1}{\lambda}
\sum_{\substack{e\in E(H),\ell(e)\geq t}}w_H(e).
\]
Integrating the above inequality over $t\in (0,\infty)$ then gives our major technical lemma (\Cref{lma:treeExchange}), which we call the \textbf{tree exchange inequality}: \[
\ell(T')\leq \frac12\ell(T)+\frac{1}{\lambda}\sum_{e\in E(H)}w_H(e)\ell(e).
\]
Note that the above analysis does not depend on the definition of $\ell$.
Expanding and rewriting the tree exchange inequality gives \[
    \ell(T)-\ell(T')\geq \sum_{S\in\mathcal S}p_S\left(\frac{|\partial_T(S)|}{2}-\frac{\delta_H(S\cap U)}{\lambda}\right).
\]
Whenever $T$ does not $2$-respect $S$, we have $|\partial_T(S)|/2-\delta_H(S\cap U)/\lambda \geq 1.5-1.1=0.4$.

This naturally suggests using multiplicative weights update (MWU) over $\mathcal S$.
Consider assigning $w_S = 1 $ for each $S\in \mathcal{S}$ initially and let $p_S\propto w_S$.
In each iteration, we want to increase the weight of each $S$ not $2$-respected by $T$ by at least a constant factor.
One natural choice is to multiply the weight of each $S\in\mathcal S$ by
\[
    \exp\left(\frac{|\partial_T(S)|}{2}-\frac{\delta_H(S\cap U)}{\lambda}\right).
\]
For any near-mincut $S$, we then have $w_S\geq \exp(0.4j)$ after $j$ iterations if none of the first $j$ trees $2$-respects $S$.
We can then prove by contradiction that every near-mincut is $2$-respected by some tree given by our MWU within $\tilde O(1)$ iterations if we can show $\log w_S\leq \tilde{O}(1)$ throughout.

However, there can be $\Theta(|U|^2)$ near-mincuts even for a cycle, so we cannot afford to perform the MWU updates over $\mathcal S$ explicitly.
We will see how the terminal ordering given by \Cref{thm:lineEmbedding} allows us to perform these updates implicitly.

\paragraph{MWU over rectangles.}
The key trick is that, although there could be $\Theta(|U|^2)$ near-mincuts, we can represent each near-mincut using only $\tilde{O}(1)$ edge sets (called rectangles), and we only need to explicitly maintain $\tilde{O}(m)$ such edge sets, which we will use as the variables for MWU.

Let $\pi=(u_1,\ldots,u_k)$ be the terminal ordering given by \Cref{thm:lineEmbedding} and denote each possible edge $\{u_i,u_j\}$ by $(i,j)$, where $i<j$.
Consider all dyadic intervals of the form $[p2^q+1,(p+1)2^q]\cap[1,k]$ for nonnegative integers $p,q$, and call the Cartesian product of two such intervals a dyadic rectangle, or simply a rectangle.
For each $S\in\mathcal S$, both $S\cap U$ and $U\setminus S$ are unions of $\tilde O(1)$ intervals in $\pi$ and hence of $\tilde O(1)$ disjoint dyadic intervals.
Thus, the edgeset $\{(i,j):i<j,\ |\{u_i,u_j\}\cap S|=1\}$ is a disjoint union of $\tilde O(1)$ rectangles (\Cref{fact:rectangleCover}).
We denote the set of these rectangles by $\mathcal R(S)$.

For each rectangle $R$, let $x_R:=|E(T)\cap R|$ and $\mu_R:=\sum_{e\in E(H)\cap R}w_H(e)/\lambda$.
Since $|\partial_T(S)|=\sum_{R\in\mathcal R(S)}x_R$ and $\delta_H(S\cap U)=\lambda\sum_{R\in\mathcal R(S)}\mu_R$, we have
\[
    \exp\left(\frac{|\partial_T(S)|}{2}-\frac{\delta_H(S\cap U)}{\lambda}\right)
    =\prod_{R\in\mathcal R(S)}\exp\left(\frac{x_R}{2}-\mu_R\right).
\]
Thus, it suffices to maintain a weight $y_R$ (initially 1) for each rectangle $R$ and multiply it by $\exp(x_R/2-\mu_R)$ in each iteration.
The weight of $S$ is then simply $\prod_{R\in\mathcal R(S)}y_R$.
Note that in each iteration, we only need to update $\tilde O(m)$ rectangle weights, since $x_R=\mu_R=0$ unless $R$ contains an edge of $T$ or $H$, and each edge belongs to only $O(\log^2 n)$ rectangles.

The above update may increase $y_R$ by a factor exponential in $x_R$ in a single iteration, which can be too large to control. So our actual algorithm in \Cref{sec:guide-trees} uses a slightly different update, which still guarantees that $w_S$ grows by a constant factor whenever $T$ does not $2$-respect $S$. We will not go into detail on the actual update.

In each iteration, we give each edge $e$ length $\ell(e)=\sum_{R\ni e}y_R$ and replace $T$ by an MST of $T\cup H$.
Using the tree exchange inequality and a potential argument (\Cref{lma:potential}), we prove that $\log w_S=\sum_{R\in\mathcal R(S)}\log y_R\leq\tilde O(1)$ throughout the algorithm.
We can then derive a contradiction if none of the first $\tilde O(1)$ trees given by our MWU $2$-respects $S$, in which $\log w_S$ increases by at least a constant in each iteration.

\subsection{Gomory-Hu Trees via SSMC}

As mentioned at the beginning of this section, to obtain a balanced decomposition, we need to find a good pivot $r\in U$.
For each $t\in U\setminus\{r\}$, let $M_t=M_G(t,r)$ be the minimal $(t,r)$-mincut and let $a_t=|M_t\cap U|$.
We call $r$ a \textbf{balanced pivot} if at least $|U|/16$ terminals $t$ satisfy $a_t\leq 15|U|/16$.
By laminarity, the maximal such mincuts are disjoint and give the desired balanced decomposition (\Cref{sec:gomory-hu-trees}).

\paragraph{Finding a balanced pivot.}
A $\tau$-connected component is \emph{large} if it contains at least $3|U|/4$ terminals.
Let $\tau^*$ be the largest integer $\tau$ for which a large $\tau$-connected component exists, and let $C^*$ be the corresponding component.
As observed in~\cite[Section~2.1]{abboud2025deterministic}, any terminal in $C^*$ is a balanced pivot (\Cref{lma:balanced-pivot}).
By binary search, it then suffices to find a large $\tau$-connected component for a given $\tau$ or determine that none exists.

For a fixed $\tau$, our algorithm starts with $A=U$ and shrinks $A$ to $\tilde{O}(1)$ candidates, maintaining the invariant that a constant fraction of $A$ lies in the large component $C$ if it exists.
We can then recover $C$ by running SSMC from each remaining candidate.
If $\tau<\lambda(U)$, all terminals lie in the same $\tau$-connected component.
Otherwise, by successively doubling the threshold and restricting $U$ to the large component found at each step, we may assume $\tau\in[\lambda(U),2\lambda(U)]$.

To see how to shrink $A$, suppose $C$ exists and fix any $v\in A\cap C$ for the analysis.
By laminarity, the maximal members of $\{M_G(t,v):t\in A\setminus C\}$ are disjoint and cover $A\setminus C$.
Each of them has value less than $\tau\leq 2\lambda(U)$, so it is disjoint from $C$ and its intersection with $A$ consists of only $\tilde{O}(1)$ intervals in the ordering from~\Cref{thm:lineEmbedding} restricted to $A$.
If there are sufficiently few such cuts, keeping every second candidate roughly halves $|A\cap C|$, since the additive error in halving $|A\setminus C|$ is only $\tilde{O}(1)$ per cut.
Otherwise, by disjointness, many of these cuts contain only $\tilde{O}(1)$ candidates each.
Using a hit-and-miss family and isolating cuts, we can recover and remove these small cuts from $A$.
In either case, our algorithm removes at least a $1/\operatorname{polylog}(n)$ fraction of the candidates, so $\tilde{O}(1)$ iterations suffice.

\paragraph{Finding disjoint mincuts.}
Given a balanced pivot $r$, it suffices to identify one representative $t$ for each maximal $M_t$ with $a_t\leq 15|U|/16$.
We can then recover these disjoint mincuts by applying the isolating cuts lemma to the representatives and $r$.
For any $X\subseteq U$, a simple perturbation of edge weights lets us compute $|M_t\cap X|$ for all $t\ne r$ in one SSMC call.
Taking $X=U$ gives all $a_t$, and $\tilde{O}(1)$ further choices of $X$ suffice to identify the representatives (\Cref{sec:disjoint-mincuts}).

\section{Single-Source Mincuts}
\label{sec:ssmc}

In this section, we propose a near-linear reduction from single-source mincuts to maxflow.

\begin{theorem}[Single-Source Mincuts]
\label{thm:SSMC}
Given a graph $G=(V,E,w)$ and a vertex $s\in V$, we can compute $\lambda(s,t)$ for all vertices $t\ne s$ in deterministic time $\tilde{O}(T_{\mathrm{MF}}(m))$.
\end{theorem}

Following the ideas of \cite{abboud2025deterministic,abboud2022breaking}, we first construct a small collection of guide trees.
More precisely, given a terminal set $U$ containing $s$ and an integer $1\leq b\leq\lambda(U)$, we construct $\tilde O(1)$ trees on $U$ such that every cut of value at most $1.1b$ is $2$-respected by some tree in the collection.
We then use these trees to compute $\lambda(s,t)$ for every $t\in U\setminus\{s\}$ with $\lambda(s,t)\leq 1.1b$.

\subsection{Construction of Guide Trees}
\label{sec:guide-trees}

\begin{theorem}[Guide Trees]
\label{thm:guideTrees}
Given a graph $G=(V,E,w)$, a terminal set $U\subseteq V$ with $|U|\geq 2$, and an integer $1\leq b\leq\lambda(U)$, we can compute a set $\mathcal{T}$ of $\tilde{O}(1)$ trees on $U$ in deterministic time $\tilde{O}(T_{\mathrm{MF}}(m))$ such that every cut $S$ with $\delta(S)\leq 1.1b$ is $2$-respected by some tree $T\in\mathcal{T}$.
\end{theorem}

Our algorithm iteratively updates a tree $T$ on $U$ using a multiplicative weights update scheme.
Intuitively, we want to increase the weight of each near-minimum $U$-Steiner cut that is not $2$-respected by $T$.
To do this efficiently, we maintain weights on dyadic rectangles, defined below.

Let $k=|U|$ and $h=\lceil\log_2(2k)\rceil$.
A \textbf{dyadic interval} is a nonempty interval of the form $[(p-1)2^q+1,p2^q]\cap[1,k]$ for integers $p\geq 1$ and $0\leq q<h$.
The Cartesian product of two dyadic intervals is called a \textbf{dyadic rectangle}, or simply a \textbf{rectangle}, when there is no ambiguity.
Let $\pi=(u_1,\dots,u_k)$ be the ordering returned by $\textsc{LineEmbedding}(G,U,b)$ and let $Q=\tilde{O}(1)$ be the integer interval bound from \Cref{thm:lineEmbedding}.
For an edge $e=u_iu_j$ with $i<j$ and a rectangle $R$, we write $e\in R$ if $(i,j)\in R$.
Note that every integer in $[1,k]$ is in at most $h$ dyadic intervals, so there are at most $k^2h^2$ rectangles and every edge is in at most $h^2$ of them.

\begin{fact}\label{fact:rectangleCover}
For every cut $S$ with $\delta(S)\leq 1.1b$, there is a collection $\mathcal{R}(S)$ of at most $4Q^2h^2=\tilde{O}(1)$ pairwise disjoint dyadic rectangles such that for any graph $F=(U,E(F))$,
\[
\partial_F(S)=\bigcup_{R\in\mathcal{R}(S)}(E(F)\cap R).
\]
\end{fact}
\begin{proof}
By \Cref{thm:lineEmbedding}, both $U\cap S$ and $U\setminus S$ are unions of at most $Q$ disjoint intervals of $\pi$.
Since every integer interval in $[1,k]$ is a union of at most $2h$ disjoint dyadic intervals, we can partition the indices of the terminals on each side of $S$ into at most $2Qh$ dyadic intervals.
For each pair of intervals $I,J$ from opposite sides with $\max I<\min J$, we include $I\times J$ in $\mathcal{R}(S)$.
The claim follows immediately.
\end{proof}

We maintain a weight $y_R$ for each dyadic rectangle $R$.
Starting with an arbitrary tree $T$ on $U$, in each iteration we compute a vertex sparsifier $H$ and replace $T$ by an MST of $T\cup H$, where the edge lengths are determined by the rectangle weights.
The weight updates are designed to guarantee the following two properties.
\begin{enumerate}
    \item For every cut $S$ with $\delta(S)\leq 1.1b$ that is not $2$-respected by the current tree $T$, the product $\prod_{R\in\mathcal{R}(S)}y_R$ increases by a constant factor.
    \item The weight of every rectangle remains polynomially bounded throughout the algorithm.
\end{enumerate}
Since $|\mathcal{R}(S)|=\tilde{O}(1)$ and all weights are initially one, these two properties imply that every cut $S$ with $\delta(S)\leq 1.1b$ is $2$-respected by some tree within $\tilde{O}(1)$ iterations.

For a graph $F=(V(F),E(F))$ with edge lengths $\ell$, let $F_{<t}=(V(F),\{e\in E(F):\ell(e)<t\})$.

\begin{algorithm}[H]
\caption{$\textsc{GuideTrees}(G,U,b)$}
\label{alg:guideTrees}
$\pi\gets\textsc{LineEmbedding}(G,U,b)$; let $Q$ be the interval bound.\\
$T\gets$ an arbitrary tree on $U$; $\mathcal{T}\gets\emptyset$; $y_R\gets 1$ for each rectangle $R$.\\
\For{$i=1,\dots,3200Q^2h^3$}{
    $\mathcal{T}\gets\mathcal{T}\cup\{T\}$.\\
    $x_R\gets|E(T)\cap R|$ and $z_R\gets y_R\cdot\frac{15+x_R}{15+x_R/2}$ for each rectangle $R$.\\
    $\ell(e)\gets\sum_{R\ni e}z_R$ for each $e\in E(T)$.\\
    $\mathcal{L}\gets\bigcup_{t}\{\text{connected components of }T_{<t}\}$.\\
    $H\gets\textsc{VertexSparsifier}(G,U,\mathcal{L})$.\\
    $\mu_R\gets\frac{1}{2b}\sum_{e\in E(H)\cap R}w_H(e)$ and $y_R\gets z_R\cdot\frac{15}{15+\mu_R}$ for each rectangle $R$.\\
    $\ell(e)\gets\sum_{R\ni e}y_R$ for each $e\in E(H)$.\\
    $T\gets\text{MST}(T\cup H)$ with respect to $\ell$, keeping parallel edges.
}
\Return $\mathcal{T}$.
\end{algorithm}

Note that $\mathcal{L}$ is laminar since the connected components of $T_{<t}$ can only merge as $t$ increases.
We first bound the total length of the new tree in each iteration.

\begin{lemma}\label{lma:treeExchange}
If an iteration of $\textsc{GuideTrees}(G,U,b)$ replaces $T$ by $T'$, then
\[
\sum_{e\in E(T')}\ell(e)\leq\frac12\sum_{e\in E(T)}\ell(e)+\frac{1}{2b}\sum_{e\in E(H)}w_H(e)\ell(e).
\]
\end{lemma}
\begin{proof}
For $t>0$, let $x_t$ and $x'_t$ be the numbers of edges $e$ with $\ell(e)\geq t$ in $T$ and $T'$, respectively, and let $\mu_t=\frac{1}{2b}\sum_{e\in E(H):\ell(e)\geq t}w_H(e)$.
We first prove that for every $t>0$,
\begin{equation}\label{eq:thresholdExchange}
x'_t\leq\frac12x_t+\mu_t.
\end{equation}
Let $\mathcal{C}$ and $\mathcal{C}'$ be the sets of connected components of $T_{<t}$ and $(T\cup H)_{<t}$, respectively.
Since $T$ is a tree, we have $x_t=|\mathcal{C}|-1$.
As $T'=\text{MST}(T\cup H)$, the connected components of $T'_{<t}$ are exactly those of $(T\cup H)_{<t}$, so $x'_t=|\mathcal{C}'|-1$.
The claim is clear when $|\mathcal{C}|=1$.
When $|\mathcal{C}|>1$, every $C\in\mathcal{C}$ is in $\mathcal{L}$, and every $(C,U\setminus C)$-cut crosses $U$, so \Cref{thm:vertexSparsifier} gives $\delta_H(C)=2\lambda_G(C,U\setminus C)\geq 2\lambda_G(U)\geq 2b$.
Let $\mathcal{C}_0$ be the set of $C\in\mathcal{C}$ such that $\ell(e)\geq t$ for every $e\in\partial_H(C)$.
Every $C\in\mathcal{C}_0$ is also in $\mathcal{C}'$, and every other component in $\mathcal{C}'$ is the union of at least two components in $\mathcal{C}\setminus\mathcal{C}_0$, so
\[
|\mathcal{C}'|\leq|\mathcal{C}_0|+\frac{|\mathcal{C}|-|\mathcal{C}_0|}{2}=\frac{|\mathcal{C}|+|\mathcal{C}_0|}{2}.
\]
Since every edge of $H$ is in $\partial_H(C)$ for at most two components $C\in\mathcal{C}$, we have
\[
2b\cdot|\mathcal{C}_0|\leq\sum_{C\in\mathcal{C}_0}\delta_H(C)\leq 2\sum_{e\in E(H):\ell(e)\geq t}w_H(e)=4b\mu_t.
\]
Thus $|\mathcal{C}'|\leq\frac12|\mathcal{C}|+\mu_t$, which gives \eqref{eq:thresholdExchange}.

Note that $\sum_{e\in E(T)}\ell(e)=\int_0^\infty x_t\,dt$, $\sum_{e\in E(T')}\ell(e)=\int_0^\infty x'_t\,dt$ and $\frac{1}{2b}\sum_{e\in E(H)}w_H(e)\ell(e)=\int_0^\infty\mu_t\,dt$.
The lemma then follows by integrating \eqref{eq:thresholdExchange} over $t$.
\end{proof}

We then show that the potential $\sum_R y_R(15+x_R)$ never increases.
\begin{lemma}\label{lma:potential}
In an iteration of $\textsc{GuideTrees}(G,U,b)$, let $y_R$ and $y'_R$ denote the weights of a rectangle $R$ at the beginning and end of the iteration, respectively, and let $x'_R=|E(T')\cap R|$ for the new tree $T'$. Then
\[
\sum_{R}y'_R(15+x'_R)\leq\sum_{R}y_R(15+x_R).
\]
\end{lemma}
\begin{proof}
For each edge $e\in E(T')$, we have $\sum_{R\ni e}y'_R\leq\ell(e)$. This holds with equality if $e$ is from $H$ and follows from $y'_R\leq z_R$ if $e$ is from $T$.
Thus by \Cref{lma:treeExchange},
\begin{align*}
\sum_R y'_Rx'_R=\sum_{e\in E(T')}\sum_{R\ni e}y'_R\leq\sum_{e\in E(T')}\ell(e)
&\leq\frac12\sum_{e\in E(T)}\ell(e)+\frac{1}{2b}\sum_{e\in E(H)}w_H(e)\ell(e)\\
&=\frac12\sum_R z_Rx_R+\sum_R y'_R\mu_R.
\end{align*}
Since $y'_R(15+\mu_R)=15z_R$ and $z_R(15+x_R/2)=y_R(15+x_R)$, we have
\[
\sum_R y'_R(15+x'_R)\leq\sum_R\left(y'_R(15+\mu_R)+\frac12z_Rx_R\right)=\sum_R z_R\left(15+\frac{x_R}{2}\right)=\sum_R y_R(15+x_R).
\]
\end{proof}

\begin{proof}[Proof of \Cref{thm:guideTrees}]
We will show that the set $\mathcal{T}$ returned by $\textsc{GuideTrees}(G,U,b)$ satisfies the requirements. Note that $|\mathcal{T}|\leq 3200Q^2h^3=\tilde{O}(1)$ by construction.

\paragraph{Correctness.}
We first bound the weight of each rectangle throughout the algorithm.
Initially, $y_R=1$ for every rectangle $R$.
As there are at most $k^2h^2$ rectangles and each tree edge is in at most $h^2$ rectangles, the initial potential is at most
\[
15k^2h^2+kh^2\leq 16k^2h^2\leq (2k)^4\leq 2^{4h}.
\]
By \Cref{lma:potential}, $y_R\leq 2^{4h}$ for every rectangle $R$ throughout the algorithm.

Suppose for contradiction that some cut $S$ with $\delta(S)\leq 1.1b$ is not $2$-respected by any tree in $\mathcal{T}$, i.e., $|\partial_T(S)|\geq 3$ in every iteration.
Fix a collection $\mathcal{R}(S)$ as in \Cref{fact:rectangleCover}. In each iteration we have $\sum_{R\in\mathcal{R}(S)}x_R=|\partial_T(S)|\geq 3$, and \Cref{thm:vertexSparsifier} gives
\[
\sum_{R\in\mathcal{R}(S)}\mu_R=\frac{\delta_H(U\cap S)}{2b}\leq\frac{\lambda_G(U\cap S,U\setminus S)}{b}\leq\frac{\delta_G(S)}{b}\leq 1.1.
\]
Hence $\prod_{R\in\mathcal{R}(S)}y_R$ is multiplied in each iteration by
\[
\prod_{R\in\mathcal{R}(S)}\frac{15+x_R}{15+x_R/2}\cdot\prod_{R\in\mathcal{R}(S)}\frac{15}{15+\mu_R}\geq\frac{12}{11}\cdot e^{-11/150}\geq e^{1/12-11/150}=e^{1/100},
\]
where we use $\frac{15+x}{15+x/2}=1+\frac{x}{30+x}\geq 1+\frac{\min\{x,3\}}{33}$ and $\frac{15}{15+\mu}\geq e^{-\mu/15}$.
Since $y_R=1$ initially, we have $\prod_{R\in\mathcal{R}(S)}y_R\geq e^{32Q^2h^3}$ after all $3200Q^2h^3$ iterations.
On the other hand, since $y_R\leq 2^{4h}$ for every rectangle $R$ and $|\mathcal{R}(S)|\leq 4Q^2h^2$, we have $\prod_{R\in\mathcal{R}(S)}y_R\leq 2^{4h\cdot 4Q^2h^2}=2^{16Q^2h^3}$, a contradiction.

\paragraph{Runtime.}
As $\textsc{LineEmbedding}$ and $\textsc{VertexSparsifier}$ take $\tilde{O}(T_{\mathrm{MF}}(m))$ time (\Cref{thm:lineEmbedding,thm:vertexSparsifier}) and MST takes $\tilde{O}(m)$ time, it suffices to show that the rest of each iteration takes $\tilde{O}(m)$ time.

We store $y_R$ explicitly only for rectangles $R$ with $y_R\neq 1$. In each iteration, $y_R$ changes only if $R$ contains an edge of $T$ or $H$. As $T$ and $H$ have $\tilde{O}(m)$ edges in total and every edge is in at most $h^2$ rectangles, all the updates of $y_R$ and all the lengths $\ell(e)$ can be computed in $\tilde{O}(m)$ time.
We represent the laminar family $\mathcal{L}$ by its inclusion tree, which has at most $2k$ nodes. We can construct this tree in $\tilde{O}(k)$ time by adding the edges of $T$ in increasing order of length, processing edges of equal length together.

By \Cref{thm:vertexSparsifier} applied to singletons, the total edge weight of $H$ is at most $2mW$.
Thus each update multiplies $y_R$ by a ratio of two $O(\log(nW))$-bit integers.
Since there are only $\tilde{O}(1)$ iterations and each edge belongs to at most $h^2$ rectangles, each weight and length can be represented exactly in $\tilde{O}(1)$ words of $O(\log(nW))$ bits.
\end{proof}

\subsection{SSMC via Guide Trees}
\label{sec:ssmcViaGuideTrees}

Given a guide tree $T$ containing $s$, our goal is to compute $\lambda(s,t)$ for every $t\in V(T)\setminus\{s\}$ such that some $(s,t)$-mincut is $2$-respected by $T$.
Recall from the proof of \Cref{thm:lineEmbedding} that the DFS ordering of $T$ crosses any cut at most twice as many times as $T$ does.
It thus suffices to consider cuts that cross at most 4 edges of the ordering.
To facilitate the recursion, we introduce two additional parameters specifying which side of the cut contains each endpoint of the ordering.

\begin{lemma}[Partial Single-Source Mincuts]
\label{lma:partialSSMC}
Let $d\geq 0$ be a fixed integer. Given a graph $G=(V,E,w)$, a root vertex $s\in V$, an ordering $\pi=(u_1,\dots,u_k)$ of a nonempty set $D\subseteq V\setminus\{s\}$, and $\alpha,\beta\in\{0,1\}$, we can compute in deterministic time $\tilde{O}(T_{\mathrm{MF}}(m))$ a value $\tilde{\lambda}(t)\geq\lambda(s,t)$ for each $t\in D$ such that $\tilde{\lambda}(t)\leq\delta(S)$ for every $(t,s)$-cut $S$ satisfying $|\partial_\pi(S)|\leq d$ and $(1_{u_1\in S}, 1_{u_k\in S})= (\alpha, \beta)$.
\end{lemma}

The algorithms in \cite{abboud2025deterministic,abboud2022breaking} perform a complicated case analysis based on the locations of the tree edges crossing the cut under consideration.
We simplify the recursion by working directly with the DFS ordering and splitting it into two halves.

All calls to $\textsc{PartialSSMC}$ share the estimates $\tilde{\lambda}(t)$, which are initialized to $\infty$ before the first call.
When a contracted set contains $s$, we still denote the contracted vertex by $s$.

\begin{algorithm}[H]
\caption{$\textsc{PartialSSMC}(G,s,\pi,d,\alpha,\beta)$}
\label{alg:partialSSMC}
\DontPrintSemicolon
Let $\pi=(u_1,\dots,u_k)$ and $D=\{u_1,\dots,u_k\}$.\\
\lIf{$\alpha=\beta=1$}{$\tilde{\lambda}(t)\gets\min\{\tilde{\lambda}(t),\lambda(D,s)\}$ for each $t\in D$.}
\lIf{$d=0$ or $k=1$}{\Return.}
$\pi_L\gets(u_1,\dots,u_{\lceil k/2\rceil})$; $\pi_R\gets(u_{\lceil k/2\rceil+1},\dots,u_k)$; let $L$ and $R$ be the underlying vertex sets.\\
\ForEach{$\gamma\in\{0,1\}$}{
    $\textsc{PartialSSMC}(G,s,\pi_L,d-1,\alpha,\gamma)$; $\textsc{PartialSSMC}(G,s,\pi_R,d-1,\gamma,\beta)$.
}
\eIf{$\alpha=\beta=1$}{
    $\textsc{PartialSSMC}(G,s,\pi_X,d,1,1)$, where $X\in\{L,R\}$ maximizes $\lambda(X,s)$.
}{
    $W_L\gets$ an $(L\cup\{s\},R)$-mincut if $\alpha=0$, and an $(L,R\cup\{s\})$-mincut otherwise.\\
    $W_R\gets V\setminus W_L$.\\
    $\textsc{PartialSSMC}(G/W_R,s,\pi_L,d,\alpha,\beta)$; $\textsc{PartialSSMC}(G/W_L,s,\pi_R,d,\alpha,\beta)$.
}
\end{algorithm}

\begin{proof}[Proof of \Cref{lma:partialSSMC}]
We will show that $\textsc{PartialSSMC}(G,s,\pi,d,\alpha,\beta)$ satisfies the requirements.

\paragraph{Correctness.}
In a call with graph $G'$ and terminal set $D'$, each update to $\tilde{\lambda}(t)$ uses the value $\lambda_{G'}(D',s)\geq\lambda_{G'}(s,t)\geq\lambda_G(s,t)$, since $t\in D'$ and contractions cannot decrease mincut values.
Thus $\tilde{\lambda}(t)\geq\lambda_G(s,t)$ throughout the algorithm.

For the upper bound, we fix some $t\in D$ and $(t,s)$-cut $S$ satisfying $|\partial_\pi(S)|\leq d$ and $(1_{u_1\in S},1_{u_k\in S})=(\alpha,\beta)$.
We prove $\tilde{\lambda}(t)\leq\delta(S)$ by induction on $d$ and $k$.

For the base case $d=0$ or $k=1$, $S$ does not cross $D$, so $D\subseteq S$ and $\alpha=\beta=1$. Hence $\tilde{\lambda}(t)\leq\lambda(D,s)\leq\delta(S)$.
Now suppose $d\geq 1$ and $k\geq 2$. For the induction step, we may assume the upper bound holds for all calls with a smaller $d$, or with the same $d$ and a smaller $k$.
We give the proof for $t\in L$.
The case $t\in R$ is symmetric, since the argument below allows $s$ to lie on either side of the separating mincut when $\alpha=\beta=0$.
Let $u=u_{\lceil k/2\rceil}$ be the last vertex of $\pi_L$.
When $|\partial_{\pi_L}(S)|\leq d-1$, the claim follows by induction on $\textsc{PartialSSMC}(G,s,\pi_L,d-1,\alpha,\gamma)$ with $\gamma=1_{u\in S}$.

We may then assume $|\partial_{\pi_L}(S)|=d$ in the rest of the proof, so all $d$ crossing edges lie in $\pi_L$.
Hence $R\cup \{u\}$ is either a subset of $S$ or disjoint from $S$ (according to the value of $\beta$).
In particular, $(1_{u_1\in S},1_{u\in S})=(\alpha,\beta)$.
\begin{itemize}
    \item When $\alpha=\beta=1$, we have $R\subseteq S$ and thus $\lambda(R,s)\leq\delta(S)$.
Recall that the algorithm recurses with parameter $d$ only on $\pi_X$, where $X\in\{L,R\}$ maximizes $\lambda(X,s)$.
If $X=L$, the claim follows by induction on $\textsc{PartialSSMC}(G,s,\pi_L,d,1,1)$.
If $X=R$, then $\lambda(L,s)\leq\lambda(R,s)\leq\delta(S)$, and the call $\textsc{PartialSSMC}(G,s,\pi_L,d-1,1,1)$ has already ensured $\tilde{\lambda}(t)\leq\lambda(L,s)$.
\item When $\alpha=0$ or $\beta=0$, note that $s\in W_L$ only if $\alpha=0$, and $s\in W_R$ only if $\beta=0$.
Let $Y\in\{S,V\setminus S\}$ be the side containing $R$. If $s\in W_R$, then $\beta=0$ and thus $s\in V\setminus S=Y$.
So $V\setminus(Y\cap W_R)$ contains $L$, is disjoint from $R$, and contains $s$ if and only if $s\in W_L$.
By the choice of $W_L$, we have $\delta(Y\cap W_R)\geq\delta(W_L)=\delta(W_R)$. By submodularity,
\[
\delta(Y\cup W_R)\leq\delta(Y)+\delta(W_R)-\delta(Y\cap W_R)\leq\delta(Y)=\delta(S).
\]
Let $S'=S\cup W_R$ if $\beta=1$, and $S'=S\setminus W_R$ if $\beta=0$.
Then $\delta(S')=\delta(Y\cup W_R)\leq\delta(S)$ and $s\notin S'$, as $s\in W_R$ only if $\beta=0$.
Moreover, $S'\cap L=S\cap L$, so $S'$ contains $t$ and satisfies the two cut conditions in \Cref{lma:partialSSMC} on $\pi_L$.
As $S'$ does not cross $W_R$, it is also a $(t,s)$-cut in $G/W_R$ with the same cut value. So induction on $\textsc{PartialSSMC}(G/W_R,s,\pi_L,d,\alpha,\beta)$ gives $\tilde{\lambda}(t)\leq\delta(S')\leq\delta(S)$.
\end{itemize}

\paragraph{Runtime.}
Each call takes $O(1)$ maxflows and linear additional time on the instance graph, so it suffices to show that the total graph size across all recursive calls is $\tilde{O}(m)$.

We first consider the subtree of the recursion tree consisting of all calls with the initial parameter $d$.
Its depth is $O(\log k)$ since each such recursive call halves the length of the ordering up to rounding.
Each non-leaf instance of size $(n',m')$ in this subtree has either one child on the same graph or two children on contracted graphs of total size at most $(n'+2,m'+n')$.
In the latter case, each edge internal to $W_L$ or $W_R$ appears in only one child, and after merging parallel edges, the two contracted vertices have total degree at most $n'$.
Since two children split the ordering into two disjoint parts, at most $k-1<n$ instances have two children.
So the instances at depth $j$ have total size at most $(3n,m+3nj)$, and the total vertex size and edge size in this subtree are $O(n\log n)$ and $O(m\log n+n\log^2 n)$, respectively.

Moreover, each nontrivial instance makes four calls with parameter $d-1$ on the same graph.
By induction on $d$, the graphs in all recursive calls have $O((m+n)\log^{2d}n)=\tilde{O}(m)$ vertices and edges in total.
\end{proof}

\paragraph{Single-source mincuts.}
By \Cref{thm:guideTrees} and \Cref{lma:partialSSMC}, running $\textsc{PartialSSMC}$ on all guide trees with all four choices of $(\alpha,\beta)$ recovers all mincut values $\lambda(s,t)\leq 1.1b$, so increasing $b$ geometrically from $1$ to $nW$ gives full SSMC.

\begin{algorithm}[H]
\caption{$\textsc{SSMC}(G,s)$}
\label{alg:SSMC}
$U\gets V$; $b\gets 1$; $\tilde{\lambda}(t)\gets\infty$ for each $t\in V\setminus\{s\}$.\\
\While{$U\neq\{s\}$}{
    \ForEach{$T\in\textsc{GuideTrees}(G,U,b)$}{
        $\pi\gets$ the first-visit order of $\text{DFS}(T)$ starting at $s$, with $s$ removed.\\
        $\textsc{PartialSSMC}(G,s,\pi,4,\alpha,\beta)$ for all $\alpha,\beta\in\{0,1\}$.
    }
    $U\gets U\setminus\{t\in U\setminus\{s\}:\tilde{\lambda}(t)\leq 1.1b\}$; $b\gets\lfloor 1.1b\rfloor+1$.
}
\Return $\tilde{\lambda}$.
\end{algorithm}

\begin{proof}[Proof of \Cref{thm:SSMC}]
We will show that $\textsc{SSMC}(G,s)$ returns $\tilde{\lambda}(t)=\lambda(s,t)$ for all $t\neq s$.

By \Cref{lma:partialSSMC}, we always have $\tilde{\lambda}(t)\geq\lambda(s,t)$.
Consider an iteration with $b\leq\lambda(U)$, and let $t\in U\setminus\{s\}$ be a vertex with $\lambda(s,t)\leq 1.1b$.
Let $S$ be the $t$-side of an $(s,t)$-mincut.
As $\delta(S)\leq 1.1b$, by \Cref{thm:guideTrees}, $S$ is $2$-respected by some tree $T\in\textsc{GuideTrees}(G,U,b)$.
Let $\pi=(u_1,\dots,u_k)$ be the ordering computed from $T$.
By the same argument as in the proof of \Cref{thm:lineEmbedding}, $\pi$ has at most $2|\partial_T(S)|\leq 4$ edges crossing $S$.
So $\textsc{PartialSSMC}(G,s,\pi,4,\alpha,\beta)$ with $(\alpha,\beta)=(1_{u_1\in S},1_{u_k\in S})$ gives $\tilde{\lambda}(t)\leq\delta(S)=\lambda(s,t)$ by \Cref{lma:partialSSMC}.

Therefore, the vertices removed from $U$ in this iteration are exactly the vertices $t\in U\setminus\{s\}$ with $\lambda(s,t)\leq 1.1b$, and they satisfy $\tilde{\lambda}(t)=\lambda(s,t)$.
As cut values are integers, every remaining vertex $t\in U\setminus\{s\}$ satisfies $\lambda(s,t)\geq\lfloor 1.1b\rfloor+1$.
If $U\ne\{s\}$, then $\lambda(U)=\min_{t\in U\setminus\{s\}}\lambda(s,t)$, so the condition $b\leq\lambda(U)$ also holds in the next iteration.
As it holds initially, all the returned values are correct.

Each iteration takes $\tilde{O}(T_{\mathrm{MF}}(m))$ time by \Cref{thm:guideTrees} and \Cref{lma:partialSSMC}, as there are $\tilde{O}(1)$ guide trees and we make four calls to $\textsc{PartialSSMC}$ per tree.
Since $b$ increases by a factor of at least $1.1$ in each iteration and $\lambda(s,t)\leq nW$ for every $t\ne s$, there are $O(\log(nW))$ iterations.
\end{proof}
\section{Gomory-Hu Trees}
\label{sec:gomory-hu-trees}

In this section, we use \Cref{thm:lineEmbedding,thm:SSMC} to construct a Gomory-Hu tree. We work with the following more general object, which allows us to recurse on subsets of the terminals. A \emph{Gomory-Hu $U$-Steiner tree} consists of a weighted tree $T$ on $U$ and a map $f:V\to U$ fixing every terminal. For every edge $uv\in E(T)$, deleting $uv$ partitions $U$ into two sets whose preimages under $f$ form a $(u,v)$-mincut of value $w_T(uv)$. Taking $U=V$ gives a Gomory-Hu tree.
\begin{theorem}\label{thm:ght}
Given a connected graph $G=(V,E,w)$ with positive integer edge weights and a nonempty set $U\subseteq V$, we can construct a Gomory-Hu $U$-Steiner tree in deterministic time $\tilde O(T_{\mathrm{MF}}(m))$. 
\end{theorem}

\subsection{Finding a large $\tau$-connected component}
\label{sec:findLargeComp}

To find a suitable pivot, we later show that it suffices to locate a sufficiently large $\tau$-connected component. For terminal set $U \subseteq U$ with $k = |U|$, we say a $\tau$-connected component $C$ in $G$ is \emph{large} if $|C \cap U|\geq 3k/4$, otherwise, we say $C$ is small. Note that at most one $\tau$-connected component can be large for each $\tau$. We next presenting a simple algorithm to find, for a fixed threshold $\tau$, either the large $\tau$-connected component or output that there are only small components. In \Cref{sec:pivot}, we show how to use this primitive to identify a suitable pivot.

\begin{lemma}\label[lemma]{lma:giant-test}
Given terminals $U$ with $k=|U|\geq2$ and an integer $\tau \geq 1$, we can find the terminal set $C\cap U$ of a large $\tau$-connected component $C$, or determine that none exists. The algorithm creates maxflow instances of total size $\tilde O(m)$ and uses $\tilde O(m)$ additional time.
\end{lemma}

It suffices to prove \Cref{lma:giant-test} for $\lambda_G(U)\leq\tau\leq 2\lambda_G(U)$. Set $U_0=U$ and $\tau_i=\min\{2^i,\tau\}$ for $0\leq i\leq\ell=\lceil\log_2\tau\rceil$. For $i=1,\ldots,\ell$, compute $\lambda_G(U_{i-1})$ using~\cite{ding2024deterministic}. If $\tau_i<\lambda_G(U_{i-1})$, set $U_i=U_{i-1}$. Otherwise, apply the algorithm to $U_{i-1}$ with threshold $\tau_i$ and set $U_i=C_i\cap U_{i-1}$ for the returned component $C_i$. This call is valid since all terminals in $U_{i-1}$ are $\tau_{i-1}$-connected, so $\tau_i\leq 2\tau_{i-1}\leq 2\lambda_G(U_{i-1})$. If the algorithm returns $\bot$ or $|U_i|<3k/4$, report that no large $\tau$-connected component exists. After the last iteration, return $U_\ell$. To see correctness, suppose a large $\tau$-connected component $C$ exists. If $C\cap U\subseteq U_{i-1}$, then the $\tau_i$-connected component containing $C$ has at least $3k/4\geq 3|U_{i-1}|/4$ terminals in $U_{i-1}$, so $C\cap U\subseteq U_i$. Thus $U_\ell=C\cap U$ by nesting. 

Let us therefore assume $\lambda_G(U)\leq\tau\leq
2\lambda_G(U)$ for the rest of the algorithm. The algorithm
maintains a set $A\subseteq U$ of candidate terminals. We show
that, if a large component $C$ exists, then after $j$ halving
steps,
\[
\frac{|A\cap C|}{|A|}\geq \frac34-\frac{j}{50h},
\qquad h=\lceil\log_2(2k)\rceil.
\]
Since there are at most $h$ halving steps, a constant fraction
of the candidates always belongs to $C$.

In each iteration, the algorithm uses a hit-and-miss family
and isolating cuts to identify candidates outside $C$. To
understand the progress made by this step, fix any
$r\in A\cap C$ for the analysis and consider the inclusion-wise
maximal minimal $(t,r)$-mincuts for $t\in A\setminus C$.
These cuts are disjoint and cover $A\setminus C$.
The hit-and-miss step recovers every such cut containing at
most $1/\epsilon$ active terminals. If the recovered cuts
allow us to delete at least $\epsilon|A|$ candidates, we do
so and start the next iteration. These deletions only
increase the fraction of candidates in $C$.

Otherwise, $|P|<\epsilon|A|$. Every maximal cut containing
at most $1/\epsilon$ active terminals contributes at least
one distinct terminal to $P$, so there are fewer than
$\epsilon|A|$ such cuts. By disjointness, there are also
fewer than $\epsilon|A|$ maximal cuts containing more than
$1/\epsilon$ active terminals. Together, these cuts cover
$A\setminus C$. Each has capacity less than
$\tau\leq2\lambda_G(U)$ and therefore occupies at most
$Q$ intervals in $\pi$. Their union consequently occupies
at most $2\epsilon Q|A|$ intervals in the order restricted
to $A$. Taking the complement, $A\cap C$ occupies at most
$2\epsilon Q|A|+1$ intervals. Keeping every second candidate
therefore retains at least
\[
\frac{|A\cap C|}{2}-\frac{2\epsilon Q|A|+1}{2}
\]
terminals of $C$. The fraction of candidates in $C$ decreases
by at most $2\epsilon Q+1/|A|$. Choosing
$\epsilon=1/(200Qh)$ and halving only while $|A|>200h$
bounds this loss by $1/(50h)$, establishing the invariant.

\begin{algorithm}[t]
\caption{$\textsc{TestLargeComponent}(G,U,\tau)$}
\label{alg:large-component}
\KwIn{Terminals $U$ with $|U|\geq2$ and $\lambda_G(U)\leq\tau\leq2\lambda_G(U)$.}
\KwOut{A component $C$ with $|C\cap U|\geq3|U|/4$, or $\bot$ if none exists.}
$k\gets|U|$; $h\gets\lceil\log_2(2k)\rceil$\;
Compute an ordering $\pi$ using $\textsc{LineEmbedding}(G,U,\lambda_G(U))$\;
Let $Q$ be its interval bound; set $\epsilon\gets1/(200Qh)$ and $A\gets U$\;
\While{$|A|>200h$}{
    $\mathcal F\gets\textsc{ConstructHitAndMissFamily}(A,\lceil1/\epsilon\rceil)$; $P\gets\emptyset$\;
    \ForEach{$H\in\{F\cup F':F,F'\in\mathcal F\}$ with $|H|\geq2$}{
        $\mathcal S\gets\textsc{ComputeIsolatingCuts}(G,\{\{v\}:v\in H\})$\;
        \ForEach{$S\in\mathcal S$ with $\delta_G(S)<\tau$ and $|S\cap U|<3k/4$}{
            $P\gets P\cup(S\cap A)$\;
        }
    }
    \tcc{If there are many candidates in small cuts, remove them and go to the next iteration; otherwise, it is safe to halve the terminal set.}
    \eIf{$|P|\geq\epsilon|A|$}{
        $A\gets A\setminus P$\label{line:large-delete}\;
    }{
        Keep only the vertices at even positions in the ordering $\pi$ restricted to $A$\label{line:large-halve}\;
    }
}
\ForEach{$v\in A$}{
    Compute $C_\tau(v)$ by an SSMC call from $v$\;
    \If{$|C_\tau(v)\cap U|\geq3k/4$}{\Return $C_\tau(v)$\;}
}
\Return $\bot$\;
\end{algorithm}

\begin{proof}[Proof of \Cref{lma:giant-test}]
Note that the algorithm reduces the size of $A$ in each iteration by at least an $\epsilon$ fraction until it is of size at most $200h$. Thus, the algorithm terminates. For correctness, it suffices to show that if a large $\tau$-connected component $C$ exists, then one of the vertices in the final set $A$ is indeed in $C$ (if no large component exists, it trivially returns $\bot$). Let us therefore assume that such a component $C$ exists.

Initially, we have that at least $3k/4$ vertices from $A$ are in $C$. We next analyze the two ways in which \Cref{alg:large-component} reduces $A$.

\paragraph{Deleting many small cuts.}  Every cut contributing to $P$ has value less than $\tau$, so it cannot split $C$. It also contains fewer than $3k/4$ terminals, so it cannot contain $C$. Hence $P\cap C=\emptyset$. In particular, the deletion in line~\ref{line:large-delete} only increases the fraction $|A\cap C|/|A|$.

\paragraph{Halving essentially halves number of terminals in the large component.}
Fix an iteration with $A\cap C\neq\emptyset$, and choose $r\in A\cap C$ for the analysis. Let $\mathcal M$ consist of the inclusion-wise maximal distinct cuts among the cuts $M_G(t,r)$ for $t \in A \setminus C$. By laminarity, the cuts in $\mathcal M$ are disjoint and cover $A\setminus C$. Each has value less than $\tau$, avoids $C$, and contains fewer than $3k/4$ terminals of $U$.

We first show that every $M_t\in\mathcal M$ with $|M_t\cap A|\leq1/\epsilon$ is returned by an isolating-cut call in this iteration, thus all such terminals in a cut $M_t \cap A$ are added to $P$. Set $B=(M_t\cap A)\setminus\{t\}$. We use the guarantee of \Cref{lma:hitAndMiss} twice for the family $\mathcal F$
already constructed on the ground set $A$. Since
$|B|\leq 1/\epsilon$ and $t,r\in A\setminus B$,
there is a set $F\in\mathcal F$ containing $t$ and avoiding
$B$, and a set $F'\in\mathcal F$ containing $r$ and
avoiding $B$. Therefore their union $H=F\cup F'$ satisfies
\[
\{t,r\}\subseteq H
\qquad\text{and}\qquad
H\cap M_t=\{t\}.
\]
The algorithm considers this union because it enumerates
all pairs of sets in $\mathcal F$.

Now suppose the algorithm takes the halving step in Line~\ref{line:large-halve}, and write $a=|A|$. Since $|P|<\epsilon a$, fewer than $\epsilon a$ cuts in $\mathcal M$ contain at most $1/\epsilon$ active terminals. Disjointness implies that fewer than $\epsilon a$ cuts contain more than $1/\epsilon$ active terminals. Thus $|\mathcal M|<2\epsilon a$. Each of these cuts occupies at most $Q$ intervals in the order of $A$. It follows that $A\setminus C$ is a union of at most $2\epsilon aQ$ intervals, and $A\cap C$ is a union of at most $\ell=2\epsilon aQ+1$ intervals.

Put $c=|A\cap C|$, and let $A'$ be the set after halving. Each interval retains at least half its terminals minus $1/2$, so $|A'\cap C|\geq(c-\ell)/2$. If $c\geq\ell$, then
\[
\frac{|A'\cap C|}{|A'|}
\geq\frac{c-\ell}{2\lfloor a/2\rfloor}
\geq\frac ca-\frac\ell a.
\]
Since $a>200h$ and $\epsilon=1/(200Qh)$,
\[
\frac\ell a=2\epsilon Q+\frac1a
<\frac{1}{100h}+\frac{1}{200h}
<\frac{1}{50h}.
\]
In particular, $c\geq\ell$ whenever $c/a\geq7/10$.

Initially $|A\cap C|/|A|\geq3/4$. Deletions of small cuts only increase this fraction. There are at most $h$ halving steps, each decreasing the fraction by less than $1/(50h)$ as long as it is at least $7/10$. Inductively, the fraction remains at least $3/4-1/50>7/10$. Thus a terminal of $C$ survives, and the final SSMC calls find $C$. Conversely, every returned component is explicitly verified to contain at least $3k/4$ terminals.

\paragraph{Runtime.}
Each deletion reduces $|A|$ by a factor of at most $1-\epsilon$, and each halving reduces it by a factor of at most $1/2$. There are therefore $O(\epsilon^{-1}\log k)=\tilde O(1)$ iterations, each making $\tilde O(1)$ isolating-cut calls. The cuts returned by one call are disjoint, so their terminal counts and contributions to $P$ can be computed by scanning their vertices in $O(n)$ time. Computing $\lambda_G(U)$, constructing the line embedding, and making the final $O(\log k)$ SSMC calls also have the claimed bounds. This proves the lemma.
\end{proof}

\subsection{Finding a Pivot}
\label{sec:pivot}

In this section, we describe a strategy to efficiently identify a pivot vertex $r \in V$ that allows us to recurse on much smaller instances. We define for $t \in U \setminus \{r\}$, $M_t = M_G(t,r)$ and $a_t = |M_t \cap U|$. We let $k = |U|$ and call $r$ a \emph{balanced pivot} if at least $k/16$ terminals $t\neq r$ satisfy $a_t\leq 15k/16$. The key idea for finding a balanced pivot $r$ is to find a connectivity threshold $\tau$ such that a large $\tau$-connected component $C$ exists while all $(\tau+1)$-connected components are small. This idea was previously suggested in \cite{abboud2025deterministic}. Here, we give a more efficient implementation. 

\paragraph{Finding the largest threshold.} We start by showing that the largest $\tau$ such that a large $\tau$-connected component exists can be identified efficiently. 

\begin{lemma}\label[lemma]{lma:largest-threshold}
For any terminal set $U$ and $k = |U| \geq2$, we can compute the largest integer $\tau^*$ admitting a large $\tau^*$-connected component, together with that component, using maxflow instances of total size $\tilde O(m)$ and $\tilde O(m)$ additional time.
\end{lemma}
\begin{proof}
The proof follows by applying a binary search over the interval $[1, mW]$ where $W = m^{O(1)}$, which establishes correctness since we assume that $G$ is connected and weights are positive integers at most $W$, so $\tau^* \in [1,mW]$.

For each value $\tau \in [1, mW]$, we can invoke \Cref{lma:giant-test} with parameter $\tau$ which either returns the large $\tau$-connected component, or certifies that there is none. Since $\tau$-connected components are nesting as $\tau$ increases, the former event certifies that $\tau^* \geq \tau$, while the latter certifies $\tau^* < \tau$. Thus, in $O(\log nW) = \log n$ binary search steps, $\tau^*$ can be found. The bound on maxflow instance sizes and additional time follow.
\end{proof}

\paragraph{Finding a balanced pivot.} We are now ready to describe our algorithm to find a balanced pivot. 

\begin{lemma}\label[lemma]{lma:balanced-pivot}
For any terminal set $U \subseteq V$ and $k = |U|$ where $k \geq 2$, we can deterministically find a balanced pivot using maxflow instances of total size $\tilde O(m)$ and $\tilde O(m)$ additional time.
\end{lemma}
\begin{proof}
We use \Cref{lma:largest-threshold} to compute $\tau^*$ and its large component $C^*$. It suffices to choose an arbitrary vertex $r\in C^*\cap U$ as the pivot. 

We henceforth call a terminal $t\neq r$ \emph{eligible} if $a_t\leq15k/16$. We prove that $r$ is balanced by a case distinction:
\begin{itemize}
    \item \underline{If $|C^*\cap U|<15k/16$:} then every terminal $t\in U\setminus C^*$ is eligible. Indeed, $\delta(M_t)<\tau^*$, so $M_t$ avoids $C^*$ and contains at most $k-|C^*\cap U|\leq k/4$ terminals. There are more than $k/16$ such terminals.
    \item \underline{Else, i.e. if $|C^*\cap U|\geq 15k/16$:} then consider $R=C_{\tau^*+1}(r)\cap U$, the terminals in the $(\tau^*+1)$-connected component of $r$. By maximality of $\tau^*$, every $(\tau^*+1)$-connected component contains fewer than $3k/4$ terminals. Thus, $|(C^*\cap U)\setminus R|> 3k/16.$ For every $t\in (C^*\cap U)\setminus R$, integrality gives $\lambda(r,t)=\tau^*$. If all these terminals are eligible, we are done.
    
    Otherwise, choose among all ineligible terminals in $(C^*\cap U)\setminus R$, a terminal $t$ with an inclusion-wise minimal set $M_t$. For each $x\in M_t\cap C^*\cap U$, we have $\lambda(r,x)=\tau^*$ and $M_x\subseteq M_t$. Thus $x\in (C^*\cap U)\setminus R$. Note that by minimality, if $M_x \subsetneq M_t$ then $x$ is eligible. Only if the cut $M_x$ is not properly contained, i.e. when $M_x=M_t$, it is ineligible. 

        We claim that all terminals $x\in M_t\cap C^*\cap U$ with
    $M_x=M_t$ belong to the $(\tau^*+1)$-connected component
    of $t$. This is immediate for $x=t$. Otherwise, suppose
    $\lambda(x,t)=\tau^*$, and orient a minimum $(x,t)$-cut
    $S$ so that $r\notin S$. If $x\in S$, then $S$ is an
    $(x,r)$-mincut, so $M_x\subseteq S$, contradicting
    $t\in M_x=M_t$. If $t\in S$, then $S$ is a
    $(t,r)$-mincut, so $M_t\subseteq S$, contradicting
    $x\in M_t$. Since $x,t\in C^*$, we already have
    $\lambda(x,t)\geq\tau^*$; hence
    $\lambda(x,t)>\tau^*$, proving the claim by integrality.

    By maximality of $\tau^*$, the component
    $C_{\tau^*+1}(t)$ contains fewer than $3k/4$ terminals.
    Thus fewer than $3k/4$ terminals in $M_t\cap C^*\cap U$ satisfy
    $M_x=M_t$. Since $t$ is ineligible and $|C^*\cap U|\geq15k/16$,
    \[
    |M_t\cap C^*\cap U|
    \geq |M_t\cap U|+|C^*\cap U|-k
    >7k/8.
    \]
    Consequently, more than $k/8$ terminals in $M_t\cap C^*\cap U$
    satisfy $M_x\subsetneq M_t$ and are eligible. This proves
    that $r$ is balanced.
\end{itemize}
The runtime bound follows from \Cref{lma:largest-threshold}.
\end{proof}
\subsection{Assembling the Gomory-Hu Tree}
\label{sec:disjoint-mincuts}
\label{sec:ght-assembly}

To obtain our final algorithm to compute a Gomory-Hu $U$-Steiner tree, we next show how a balanced pivot $r$ can be used to recurse efficiently. Recall that $M_t=M_G(t,r)$ and that
$t\neq r$ is eligible if $a_t=|M_t\cap U|\leq 15k/16$. We would
like to split off the maximal cuts $M_t$ of eligible
terminals. By laminarity, these cuts are disjoint and cover all
eligible terminals. Thus each contains at most $15k/16$ terminals
and together they contain at least $k/16$ terminals.

\paragraph{Computing number of terminals in each mincut.} We start by giving a simple procedure to compute all values $a_t$ for $t \in U \setminus \{r\}$. In fact, we give a slightly more general result.

\begin{lemma}\label{lma:computeAt}
Given a balanced pivot $r$, and a subset $X \subseteq U$, we can compute $|M_t\cap X|$ for all $t\in U\setminus\{r\}$ by a single call to
\Cref{thm:SSMC}.
\end{lemma}
\begin{proof}
Consider the following changes to $G$: we replace edge weights $w(e)$ by $(k+1)w(e)$ for
every edge $e$ and add a unit-weight edge from $r$ to each vertex in $X\setminus\{r\}$. In the resulting graph $G'$, we have
\[
    \lambda_{G'}(r,t)=(k+1)\lambda_G(r,t)+|M_t\cap X|.
\]
Indeed, since the weights are integral and $|X|\leq k$, the new
edges only break ties. Among all $(t,r)$-mincuts $S$ in $G$, the cut $M_t$ minimizes $|S\cap X|$ since it is contained in all of them. Taking the remainder modulo $k+1$ gives the desired counts.
\end{proof}

\paragraph{Finding a representative for each maximal mincut.}
We now use Lemma~\ref{lma:computeAt} to find the maximal cuts of eligible
terminals, together with a representative for each cut.

\begin{lemma}\label[lemma]{lma:disjoint-rooted-cuts}
Given a balanced pivot $r$, we can compute the inclusion-wise maximal
members of $\{M_t:t\text{ is eligible}\}$, together with one such
$t$ per cut, in deterministic time $\tilde O(T_{\mathrm{MF}}(m))$.
\end{lemma}

\begin{algorithm}[t]
\caption{$\textsc{MaximalEligibleCuts}(G,U,r)$}
\label{alg:maximal-eligible-cuts}
$k\gets |U|$, $\mathcal M\gets\emptyset$\;
Compute all $a_t$ using Lemma~\ref{lma:computeAt} with $X=U$\;
$P\gets\{t\in U\setminus\{r\}:a_t\leq 15k/16\}$\;
$\mathcal F \gets $ collection of sets such that for each ordered pair of terminals $x,y$, there is at least one set containing $x$ but not $y$.\;
\For{$i=\lfloor\log_2 k\rfloor,\ldots,0$}{
    $B_i\gets\{t\in P:a_t\geq 2^i\}$\;
    \lIf{$B_i=\emptyset$}{\textbf{continue}}
    \tcc{Keep exactly one candidate in each cut $M_t$ with $t\in B_i$.}
    $A\gets B_i$\;
    \ForEach{$F\in\mathcal F$}{
        Compute $c_t=|M_t\cap X|$ for all $t\in A$ using Lemma~\ref{lma:computeAt} with $X=A\cap F$\;
        $A\gets A\setminus\{t\in A\setminus F:c_t>0\}$\;
    }
    \tcc{Keep $A$ fixed and identify the candidate in each cut.}
    \ForEach{$F\in\mathcal F$}{
        Compute $c_{t,F}=|M_t\cap X|$ for all $t\in B_i$ using Lemma~\ref{lma:computeAt} with $X=A\cap F$\;
    }
    Group the terminals $t\in B_i$ by their vectors $(c_{t,F})_{F\in\mathcal F}$\;
    Let $R$ contain one terminal $t$ maximizing $a_t$ in each group\;
    $(S_t)_{t\in R\cup\{r\}}\gets
    \textsc{ComputeIsolatingCuts}(G,\{\{t\}:t\in R\cup\{r\}\})$\;
    \tcc{Add maximal mincuts to $\mathcal{M}$ and remove all covered mincuts from $P$.}
    \ForEach{$t\in R$}{
        $\mathcal M\gets\mathcal M\cup\{(S_t,t)\}$\;
        $P\gets P\setminus S_t$\;
    }
}
\Return $\mathcal M$\;
\end{algorithm}

\begin{proof}
We give pseudocode for our primitive in \Cref{alg:maximal-eligible-cuts}. The algorithm first computes all values $a_t$. Throughout the algorithm,
$P$ consists of the eligible terminals that are not yet contained
in any cut in $\mathcal M$. To construct $\mathcal F$, number the
terminals from $1$ to $k$. For each bit $0 \leq i \leq \lceil \log k \rceil$, include in $\mathcal F$ first 
the set of all terminals whose identifier has the $i$-th bit set to $0$, then the set of terminals with the $i$-th bit set to $1$.
Thus, for any distinct $x,y\in U$, some $F\in\mathcal F$ contains $x$ and avoids $y$. We also refer to the sets $F$ in $\mathcal{F}$ as red-blue colorings where we consider vertices in $F$ as red and in the remainder as blue.

We show inductively that at the start of iteration $i$ all cuts in
$\mathcal M$ are maximal and every $t\in P$ has $a_t<2^{i+1}$.
Initially, $\mathcal M=\emptyset$ and $a_t\leq k<2^{\lfloor\log_2 k\rfloor+1}$. Let us now describe and analyze an iteration of the outer for-loop.

\paragraph{Finding one terminal in each cut.}
We claim that after the first loop over $\mathcal F$, every $t\in B_i$
satisfies $|M_t\cap A|=1$. Initially, $t$ itself belongs to $A$.
Consider a coloring. If $M_t$ contains a red terminal of $A$, this
terminal survives. Otherwise, no $y\in M_t\cap A$ is deleted since
$M_y\subseteq M_t$. Thus $M_t\cap A$ remains nonempty.

After all colorings, the cuts of the surviving terminals are disjoint.
Indeed, if $x,y\in A$ are distinct and $M_x\subseteq M_y$, then $y$
would have been deleted when $x$ was red and $y$ was blue. The claim
follows by laminarity. Hence, if $M_t$ contained two surviving
terminals, it would contain two disjoint cuts with at least $2^i$
terminals each, contradicting $a_t<2^{i+1}$.

\paragraph{Recovering the maximal cuts.}
In the second loop, $c_{t,F}$ is one precisely when the unique
terminal in $M_t\cap A$ lies in $F$. The vector of answers thus
identifies this terminal. By laminarity, two cuts for terminals in
$B_i$ intersect if and only if they contain the same terminal of $A$.
Since strict inclusion implies a strict increase in $a_t$, choosing
a terminal maximizing $a_t$ in each group gives exactly the maximal
cuts among $\{M_t:t\in B_i\}$.

These cuts are also maximal among all eligible cuts. Indeed, if
$M_t\subsetneq M_y$ for an eligible $y$, then $a_y>a_t\geq 2^i$.
Moreover, $y$ must still belong to $P$, since any previously returned
cut containing $y$ would also contain $M_y$ and hence $t$.
Thus $y\in B_i$, a contradiction for $t\in R$.

For each $t\in R$, the cut $M_t$ isolates $t$ from the other
terminals in $R\cup\{r\}$ by disjointness. Conversely, any such
isolating cut separates $t$ from $r$. Hence Lemma~\ref{lma:isoCuts}
returns $S_t=M_t$. Together, these cuts cover $B_i$, so every
terminal remaining in $P$ has $a_t<2^i$, as desired.

Since $a_t\geq 1$ for every $t\neq r$, we have $B_0=P$ at the
start of the last iteration. Thus $P$ is empty at termination and
$\mathcal M$ contains exactly one pair for each maximal eligible cut.

\paragraph{Runtime.}
Each of the $O(\log k)$ iterations makes $O(\log k)$ calls to
Lemma~\ref{lma:computeAt} and at most one call to Lemma~\ref{lma:isoCuts}.
Grouping the terminals and removing the terminals of the returned
cuts from $P$ takes $\tilde O(n)$ time per iteration. The claimed
bound follows.
\end{proof}

\begin{proof}[Proof of \Cref{thm:ght}]
We maintain a tree whose vertices are the parts of a partition
of $V$, initially just $V$. In each round, we refine every part
$B$ containing at least two terminals.

\paragraph{Refining a part.}
Delete $B$ temporarily from the tree. In $G$, contract the union
of the parts in each resulting component to a single vertex.
Thus in the resulting graph $G_B$, each neighbor of $B$ corresponds
to one contracted vertex.

Apply \Cref{lma:balanced-pivot,lma:disjoint-rooted-cuts} in $G_B$
with terminals $B\cap U$, obtaining a pivot $r$ and disjoint
mincuts $S_i=M_{G_B}(t_i,r)$ for $1\leq i\leq q$. Replace $B$ by
a star with leaves $B\cap S_i$ and center $B\setminus\bigcup_i S_i$.
Give the edge to leaf $i$ weight $\delta_{G_B}(S_i)$. Reattach
each former neighbor of $B$ to leaf $i$ if its contracted vertex
lies in $S_i$, and to the center otherwise.

Leaf $i$ contains $t_i$ and the center contains $r$. Once each
part contains a unique terminal, identify the part with this terminal
in $T$ and map all its vertices to it under $f$.

\paragraph{Correctness.}
We first show by induction that deleting any tree edge partitions
$V$ into the two sides of a mincut for the pair for which we added
the edge. All old edges continue to define the same cuts since
the new star is connected.

By induction, each set $S$ contracted in $G_B$ is a mincut
separating some $s\in S$ from some $t\notin S$. These contractions
preserve all mincut values within $B$. Indeed, for $u,v\in B$,
let $X$ be the side containing $s$ of a mincut separating $u$
and $v$. Then $X\cap S$ separates $s$ from $t$, so by submodularity
\[
    \delta(X\cup S)\leq \delta(X)+\delta(S)-\delta(X\cap S)
    \leq\delta(X).
\]
Thus $X\cup S$ still gives a mincut separating $u$ and $v$.
Since the contracted sets are disjoint, we can put each of them
on one side of the cut in turn. Now deleting the edge to leaf $i$
gives exactly $S_i$ with its contracted vertices expanded, by our
rule for reattaching neighbors. Hence it gives a $(t_i,r)$-mincut in $G$.

It remains to show that each edge induces a mincut between its
\emph{final} endpoints. We argue in reverse order of insertion.
When we added an edge $e$ for $t_i,r$, it alone joined their parts.
Since old cuts never change, every other edge on the final
$t_i$--$r$ path was added later.
Each has weight at least $w_T(e)=\lambda_G(t_i,r)$ since its cut
separates $t_i$ from $r$. Any cut of weight less than $w_T(e)$
leaves $t_i$ and $r$ on the same side and, by induction, cannot
separate the endpoints of any other edge on their path. Hence it
cannot separate the endpoints of $e$ either.

\paragraph{Runtime.}
Each leaf contains at most $15|B\cap U|/16$ terminals. So does the
center since the leaves cover all eligible terminals and $r$ is
balanced. Thus $O(\log k)$ rounds suffice.

To obtain the graph for leaf $i$, contract the complement of $S_i$
in $G_B$. For the center, contract each $S_i$. All other graphs
are unchanged. We can form these graphs by scanning the edges of
$G_B$ once, sending each to at most three graphs, and merging
parallel edges.

At any time, the graphs have at most $n+2(k-1)$ vertices in total,
since each tree edge accounts for one contracted vertex at each
endpoint. To count edges, root the tree arbitrarily. In each
nonroot part $B$, at most $|V(G_B)|$ edges are incident to the
contracted vertex corresponding to its parent. Every remaining
edge in $G_B$ comes from an edge $uv$ of $G$ for which $B$ is
the lowest common ancestor of the parts containing $u$ and $v$.
Thus there are at most $m$ such edges over all parts.

The graphs therefore have total size $O(m+n)$ per round. Only
contractions of $G$ enter subsequent rounds, so weights remain
polynomially bounded. The time bound now follows from
\Cref{lma:balanced-pivot,lma:disjoint-rooted-cuts}.
\end{proof}

\section*{Acknowledgment} 
The main proofs were developed using ChatGPT Astra 6.2, 6.3 with guided prompts. The algorithm and proof have been fully verified, rewritten, and organized by the authors. The authors are responsible for the correctness and originality of all content, including references.

\bibliographystyle{alpha}
\bibliography{refs}

\appendix
\section{Vertex Sparsifier}
\label{sec:vertexSparsifier}

We prove \Cref{thm:vertexSparsifier} by constructing a multiflow in $G$ and treating each flow path as an edge between its endpoints in $H$.
\begin{definition}\label{def:flows}
Let $G=(V,E,w)$ be a graph and $U\subseteq V$ be a set of terminals. Fix an arbitrary orientation of the edges of $G$.
A \textbf{demand} is a vector $\mathbf{d}\in\mathbb{R}^V$ whose entries sum to $0$.
A \textbf{flow} routing $\mathbf{d}$ is a vector $f\in\mathbb{R}^E$ with $|f(e)|\leq w(e)$ for $e\in E$ such that each vertex $v$ receives a net flow of $\mathbf{d}(v)$, i.e.,
\[
\sum_{e\text{ into }v}f(e)-\sum_{e\text{ out of }v}f(e)=\mathbf{d}(v),
\]
where $f(e)<0$ means that $|f(e)|$ units of flow are sent through the reversal of $e$.

A \textbf{multiflow} $\mathcal{P}$ is a collection of paths in $G$, each between two distinct terminals and with a value $\mathrm{val}(P)>0$, such that for each $e\in E$, the paths traversing $e$ have total value at most $w(e)$.
For $A\subseteq U$, we write $\delta_{\mathcal{P}}(A)$ for the total value of the paths in $\mathcal{P}$ between $A$ and $U\setminus A$.

\end{definition}

We set $\lambda_G(\emptyset,U)=\lambda_G(U,\emptyset)=0$.
Every path between $A$ and $U\setminus A$ crosses every $(A,U\setminus A)$-cut, so any multiflow $\mathcal{P}$ satisfies $\delta_{\mathcal{P}}(A)\leq\lambda_G(A,U\setminus A)$ for all $A\subseteq U$.
Our goal is to achieve equality simultaneously for all $A\in\mathcal{L}$.

As explicitly representing all paths of a multiflow can take $\Omega(mn)$ space, we use the following implicit representation. For $P\in\mathcal{P}$, we call $(u,v,e_u,e_v,\mathrm{val}(P))$ its \textbf{record}, where $u,v$ are the endpoints, and $e_u,e_v$ are the first and last edges of $P$.
As we may have the same records appearing, we treat records as a multiset.

\begin{lemma}\label{lma:multiflow}
Given a graph $G=(V,E,w)$, a set of terminals $U\subseteq V$, and a laminar family $\mathcal{L}$ of subsets of $U$, we can compute the records of a multiflow $\mathcal{P}$ of $\tilde{O}(m)$ paths with half-integral values in deterministic time $\tilde{O}(T_{\mathrm{MF}}(m))$ such that $\delta_{\mathcal{P}}(A)\leq\lambda_G(A,U\setminus A)$ for any $A\subseteq U$ and $\delta_{\mathcal{P}}(A)=\lambda_G(A,U\setminus A)$ for $A\in\mathcal{L}$.
\end{lemma}

\begin{proof}[Proof of \Cref{thm:vertexSparsifier}]
$\textsc{VertexSparsifier}(G,U,\mathcal{L})$ computes the records of the multiflow $\mathcal{P}$ from \Cref{lma:multiflow}.
For each record $(u,v,e_u,e_v,\alpha)$, it adds to $H$ an edge $uv$ of weight $2\alpha$. After merging parallel edges, $H$ has integer weights and $\tilde{O}(m)$ edges, and $\delta_H(A)=2\delta_{\mathcal{P}}(A)$ for $A\subseteq U$.
The theorem now follows from \Cref{lma:multiflow}.
\end{proof}

It remains to construct the multiflow in \Cref{lma:multiflow}. At each recursive step, we choose a balanced set $A$ in a laminar extension of $\mathcal L$ and recurse on the two graphs obtained by contracting opposite sides of an \((A,U\setminus A)\)-mincut. Since both recursive multiflows saturate every cut edge, we can join paths across each such edge using only their records. We handle the three-terminal case in \Cref{sec:baseCase} and give the recursive algorithm in \Cref{sec:multiflowAlg}.

\subsection{Base Case: \texorpdfstring{$|U|=3$}{|U|=3}}
\label{sec:baseCase}

With three terminals, every nontrivial bipartition of $U$ isolates one terminal, so the three values $\lambda_G(u,U\setminus\{u\})$, $u\in U$, uniquely determine the required total flow between each pair of terminals.
We realize these values using two half-integral flows and then decompose them into paths.

For a vertex $v$, let $\mathbf{1}_v\in\mathbb{R}^V$ be the indicator vector of $v$. A flow routing the demand $q(\mathbf{1}_v-\mathbf{1}_u)$ then sends $q$ units of flow from $u$ to $v$.

\begin{lemma}\label{lma:threeTerminals}
Given a graph $G=(V,E,w)$ and a set of three terminals $U=\{a,b,c\}\subseteq V$, let $\lambda_u=\lambda_G(u,U\setminus\{u\})$ for each $u\in U$, and let
\[
q_{ab}=\frac{\lambda_a+\lambda_b-\lambda_c}{2},\qquad
q_{ac}=\frac{\lambda_a+\lambda_c-\lambda_b}{2},\qquad
q_{bc}=\frac{\lambda_b+\lambda_c-\lambda_a}{2}.
\]
Then we can compute two half-integral flows $f_1$ and $f_2$ in deterministic time $\tilde{O}(T_{\mathrm{MF}}(m))$ such that $f_1$ routes $q_{ab}(\mathbf{1}_b-\mathbf{1}_a)+q_{ac}(\mathbf{1}_c-\mathbf{1}_a)$, $f_2$ routes $q_{bc}(\mathbf{1}_c-\mathbf{1}_b)$, and $|f_1(e)|+|f_2(e)|\leq w(e)$ for $e\in E$.
\end{lemma}

\begin{proof}
The three values $\lambda_a,\lambda_b,\lambda_c$ satisfy the triangle inequalities by submodularity, so $q_{ab},q_{ac},q_{bc}$ are nonnegative.
$\lambda_a,\lambda_b,\lambda_c$ can be computed by three maxflow calls on $G$.
To obtain $f_1$ and $f_2$, we first route the sum and the difference of their demands independently.
Let $g_1$ and $g_2$ be integral flows routing the demands
\[
\mathbf{d}_1=-\lambda_a\mathbf{1}_a+(\lambda_a-\lambda_c)\mathbf{1}_b+\lambda_c\mathbf{1}_c
\quad\text{and}\quad
\mathbf{d}_2=-\lambda_a\mathbf{1}_a+\lambda_b\mathbf{1}_b+(\lambda_a-\lambda_b)\mathbf{1}_c.
\] 
The triangle inequalities give $|\mathbf{d}_i(u)|\leq\lambda_u$ for each $u\in U$ and $i\in\{1,2\}$.
These bounds verify all cut constraints since every cut separating terminals isolates one of them.
Thus one maxflow computation suffices to find each integral flow $g_i$.
Let $f_1=(g_1+g_2)/2$ and $f_2=(g_1-g_2)/2$, which are half-integral.
Then $f_1$ and $f_2$ route $(\mathbf{d}_1+\mathbf{d}_2)/2=q_{ab}(\mathbf{1}_b-\mathbf{1}_a)+q_{ac}(\mathbf{1}_c-\mathbf{1}_a)$ and $(\mathbf{d}_1-\mathbf{d}_2)/2=q_{bc}(\mathbf{1}_c-\mathbf{1}_b)$, respectively. Moreover, for $e\in E$, we have
\[
|f_1(e)|+|f_2(e)|=\max\{|g_1(e)|,|g_2(e)|\}\leq w(e).\qedhere
\]
\end{proof}

\paragraph{Flow decomposition.}
Decomposing $f_1$ and $f_2$ from \Cref{lma:threeTerminals} into paths gives the desired multiflow.
We then show how to compute the records without explicitly constructing the paths.

\begin{algorithm}[H]
\caption{$\textsc{Decompose}(G,f)$}
\label{alg:decompose}
\DontPrintSemicolon
$g\gets$ the flow obtained by canceling directed cycles in $f$~\cite{sleator1983dynamic}.\\
$\mathcal{P}\gets\emptyset$; $R\gets V$.\\
\ForEach{$e\in E$ with $g(e)\neq 0$}{
    Add $(u,v,e,e,|g(e)|)$ to $\mathcal{P}$, where the flow $g$ through $e$ is from $u$ to $v$.
}
\While{$R\neq\emptyset$}{
    $v\gets$ a vertex in $R$ that is an endpoint of the fewest paths in $\mathcal{P}$.\\
    \While{$\mathcal{P}$ contains records $(x,v,e_x,\cdot,\alpha)$ and $(v,y,\cdot,e_y,\beta)$}{
        $\gamma\gets\min\{\alpha,\beta\}$.\\
        Decrease $\alpha$ and $\beta$ by $\gamma$, then remove zero-valued records.\\
        Add $(x,y,e_x,e_y,\gamma)$ to $\mathcal{P}$.
    }
    Remove $v$ from $R$.
}
\Return $\mathcal{P}$.
\end{algorithm}

\begin{lemma}\label{lma:flowDecomp}
Given a graph $G=(V,E,w)$ and a half-integral flow $f$ routing a demand $\mathbf{d}$, $\textsc{Decompose}(G,f)$ computes in deterministic time $\tilde{O}(m+n)$ the records of a multiflow $\mathcal{P}$ with terminal set $\{v\in V:\mathbf{d}(v)\neq 0\}$.
The multiflow consists of at most $m$ paths with half-integral values and satisfies the following properties.
\begin{enumerate}
    \item each path in $\mathcal{P}$ is from a vertex $u$ with $\mathbf{d}(u)<0$ to a vertex $v$ with $\mathbf{d}(v)>0$;
    \item for $v\in V$, paths in $\mathcal{P}$ starting or ending at $v$ have total value $|\mathbf{d}(v)|$;
    \item for $e\in E$, paths in $\mathcal{P}$ traversing $e$ have total value at most $|f(e)|$.
\end{enumerate}
\end{lemma}

\begin{proof}
Canceling directed cycles preserves the demand and half-integrality and ensures that $|g(e)|\leq |f(e)|$ for every $e\in E$.
The initial records represent edges directed along $g$. In the inner loop, the paths from $x$ to $v$ and from $v$ to $y$ meet only at $v$, since both follow the acyclic directed support of $g$. Their concatenation is a path from $x$ to $y$ with first edge $e_x$ and last edge $e_y$.

We maintain the following invariants.
\begin{enumerate}[label=(\alph*)]
    \item for $v\in V$, the paths ending at $v$ have total value $\mathbf{d}(v)$ more than the paths starting at $v$;
    \item for $e\in E$, the paths traversing $e$ have total value at most $|f(e)|$;
    \item no vertex in $V\setminus R$ is both the start of one path and the end of another.
\end{enumerate}
Initially, (a) holds because $g$ routes $\mathbf{d}$, (b) follows from $|g(e)|\leq |f(e)|$ for $e\in E$, and (c) is vacuous.
Each iteration of the inner loop replaces $\gamma$ units of flow on each of the two paths by $\gamma$ units on their concatenation, preserving (a) and (b).
It removes at least one record incident to $v$ and creates none incident to $v$.
When the inner loop terminates, (c) holds for $v$ by the stopping condition.
Subsequent concatenations preserve (c), since they only inherit the starting vertex of the first path and the ending vertex of the second.

At termination, (a) and (c) imply that the total values of paths starting and ending at each vertex $v$ are $\max\{-\mathbf{d}(v),0\}$ and $\max\{\mathbf{d}(v),0\}$, respectively.
This proves Properties 1 and 2. Property 3 follows from (b).
All recorded values remain half-integral since the inner loop only takes minima and differences.

\paragraph{Runtime.} Canceling directed cycles takes $O(m\log n)$ time.
Let $M\leq m$ be the initial number of records.
An iteration of the inner loop removes at least one record and adds at most one, so $|\mathcal{P}|\leq M$ throughout.
When $|R|=r$, the chosen vertex $v$ is an endpoint of at most $2M/r$ records, so the inner loop runs for at most $2M/r$ iterations.
Summing over $r$ gives at most $\sum_{r=1}^{n}2M/r=O(m\log n)$ iterations in total.
We keep doubly linked lists of incoming and outgoing records at each vertex and a heap on $R$ keyed by the number of incident records.
Each iteration of the inner loop updates $O(1)$ list entries and heap keys in $O(\log n)$ time, giving the claimed runtime.
\end{proof}

\subsection{The Recursive Algorithm}
\label{sec:multiflowAlg}

We may assume $|U|>1$.
Given the inclusion tree of $\mathcal{L}$, we preprocess $\mathcal{L}$ by discarding $\emptyset$, adding $U$ and all singletons, and grouping siblings to make the inclusion tree binary.
This takes $O(|U|)$ time and can only strengthen the guarantee in \Cref{lma:multiflow}.
For $|U|>3$, we can find an inclusion-minimal set of size greater than $2|U|/3$ in $O(|U|)$ time.
A largest child $A$ of this set satisfies $|U|/3\leq |A|\leq 2|U|/3$.

We keep parallel edges distinct under contraction so that we can match paths along the same cut edge.
To bound the total graph size at each depth, we handle edges between terminals separately as one-edge paths (Lines~\ref{line:multiflow-terminals}--\ref{line:multiflow-remove}).

\begin{algorithm}[H]
\caption{$\textsc{Multiflow}(G,U,\mathcal{L})$}
\label{alg:multiflow}
$\mathcal{P}\gets\emptyset$.\\
\ForEach{$e=(u,v)\in E$, $u,v\in U$\label{line:multiflow-terminals}}{
    Add $(u,v,e,e,w(e))$ to $\mathcal{P}$ and remove $e$ from $G$.\label{line:multiflow-remove}
}
\If{$|U|=2$}{
    $f\gets$ an integral maxflow between the two terminals.\\
    \Return $\mathcal{P}\cup\textsc{Decompose}(G,f)$.
}
\If{$|U|=3$}{
    $f_1,f_2\gets$ flows from \Cref{lma:threeTerminals}.\\
    \Return $\mathcal{P}\cup\textsc{Decompose}(G,f_1)\cup\textsc{Decompose}(G,f_2)$.
}
$A\gets$ a set in $\mathcal{L}$ with $|U|/3\leq|A|\leq 2|U|/3$; $X\gets$ an $(A,U\setminus A)$-mincut.\\
$G_1\gets G/(V\setminus X)$ with contracted vertex $x$; $G_2\gets G/X$ with contracted vertex $y$.\\
$U_1\gets A\cup\{x\}$; $U_2\gets(U\setminus A)\cup\{y\}$.\\
$\mathcal{L}_1\gets\{B\in\mathcal{L}:B\subseteq A\}\cup\{\{x\},U_1\}$.\\
$\mathcal{L}_2\gets\{B\in\mathcal{L}:B\cap A=\emptyset\}\cup\{(B\setminus A)\cup\{y\}:B\in\mathcal{L},\,A\subseteq B\}$.\\
$\mathcal{P}_1\gets\textsc{Multiflow}(G_1,U_1,\mathcal{L}_1)$; $\mathcal{P}_2\gets\textsc{Multiflow}(G_2,U_2,\mathcal{L}_2)$.\\
Replace each record $(u,v,e_u,e_v,\alpha)$ in $\mathcal{P}_1$ with $u=x$ or in $\mathcal{P}_2$ with $v=y$ by $(v,u,e_v,e_u,\alpha)$.\\
\While{there are $(u,x,e_u,e,\alpha)\in\mathcal{P}_1$ and $(y,v,e,e_v,\beta)\in\mathcal{P}_2$}{
    $\gamma\gets\min\{\alpha,\beta\}$.\\
    Add $(u,v,e_u,e_v,\gamma)$ to $\mathcal{P}$.\\
    Decrease $\alpha$ and $\beta$ by $\gamma$, then remove zero-valued records.
}
\Return $\mathcal{P}\cup\mathcal{P}_1\cup\mathcal{P}_2$.
\end{algorithm}

\begin{proof}[Proof of \Cref{lma:multiflow}]
Note that removing the edges between terminals does not affect correctness, since for $B\subseteq U$, an edge $e$ between two terminals contributes $w(e)$ to both $\delta_{\mathcal{P}}(B)$ and $\lambda_G(B,U\setminus B)$ if $e\in E(B,U\setminus B)$, and to neither otherwise.
We then prove correctness of \Cref{alg:multiflow} by induction on $|U|$.
The base case $|U|=2$ follows from one maxflow call and \Cref{lma:flowDecomp}.
The case $|U|=3$ follows from \Cref{lma:threeTerminals,lma:flowDecomp}, as $q_{ab}+q_{ac}=\lambda_a$, $q_{ab}+q_{bc}=\lambda_b$ and $q_{ac}+q_{bc}=\lambda_c$.

For the induction step, assume $|U|>3$.
Both recursive instances inherit binary inclusion trees.
For $\mathcal{L}_1$, we take the subtree rooted at $A$ and add a new root with children $A$ and $\{x\}$.
For $\mathcal{L}_2$, we replace this subtree in the original tree by a leaf $\{y\}$.

We then prove the properties required by \Cref{lma:multiflow}.
By the induction hypothesis, $\mathcal{P}_1$ and $\mathcal{P}_2$ satisfy the guarantees of the lemma.
We first show that $\mathcal{P}$ is a multiflow in $G$.
As $X$ is an $(A,U\setminus A)$-mincut, $\lambda_{G_1}(x,A)$ equals $\delta_G(X)$, the total weight of the edges at $x$ in $G_1$.
Since $\{x\}\in\mathcal{L}_1$, the paths in $\mathcal{P}_1$ ending at $x$ also have total value $\delta_G(X)$.
So for $e\in\partial_G(X)$, the paths in $\mathcal{P}_1$ ending at $x$ with last edge $e$ have total value $w(e)$, and no other path in $\mathcal{P}_1$ traverses $e$.
The same holds for $\mathcal{P}_2$ and $y$.
Thus the while loop matches all records at $x$ and $y$. Joining two paths along $e\in\partial_G(X)$ gives a path in $G$ since their remaining portions lie on opposite sides of $X$. Hence $\mathcal{P}$ is a multiflow in $G$ with half-integral values.

By definition of a multiflow, $\delta_{\mathcal{P}}(B)\leq\lambda_G(B,U\setminus B)$ for $B\subseteq U$.
It remains to prove $\delta_{\mathcal{P}}(B)=\lambda_G(B,U\setminus B)$ for $B\in \mathcal{L}$.
As $\mathcal{L}$ is laminar, we have $B\subseteq A$, $B\cap A=\emptyset$, or $A\subseteq B$.
If $B\subseteq A$, the paths in $\mathcal{P}$ between $B$ and $U\setminus B$ are obtained from the paths in $\mathcal{P}_1$ between $B$ and $U_1\setminus B$, so $\delta_{\mathcal{P}}(B)=\delta_{\mathcal{P}_1}(B)=\lambda_{G_1}(B,U_1\setminus B)$.
By submodularity, some $(B,U\setminus B)$-mincut in $G$ is a subset of $X$, so $\lambda_{G_1}(B,U_1\setminus B)=\lambda_G(B,U\setminus B)$.
Otherwise, let $B'=B$ if $B\cap A=\emptyset$, and $B'=(B\setminus A)\cup\{y\}$ if $A\subseteq B$. Then $B'\in\mathcal{L}_2$, and symmetrically, $\delta_{\mathcal{P}}(B)=\delta_{\mathcal{P}_2}(B')=\lambda_{G_2}(B',U_2\setminus B')=\lambda_G(B,U\setminus B)$.

\paragraph{Runtime.}
Each call computes $O(1)$ maxflows on its graph. We group the records ending at $x$ by their last edge and those starting at $y$ by their first edge, so each iteration of the while loop takes $O(1)$ time. The additional time of a call is near-linear in the instance size and the number of records returned by its recursive calls.

Since $|U_i|\leq 2|U|/3 + 1$ for $i\in\{1,2\}$, the recursion depth is $O(\log |U|)$.
We then show that the total graph size is $\tilde{O}(m)$ for both vertices and edges.
Consider a call on a graph with $n'$ vertices whose two child instances have $n_1$ and $n_2$ vertices. We then have $n_1-2+n_2-2=n'-2$ by construction, giving $O(n)$ total vertices per depth.
For the edge count, observe that each non-terminal belongs to at most one instance at any fixed depth and retains its original degree.
After Lines~\ref{line:multiflow-terminals}--\ref{line:multiflow-remove}, every edge has a non-terminal endpoint and is passed to at most two child instances.
Hence the total number of edges at any depth is at most $2\sum_{v\in V\setminus U}\deg_G(v)\leq 4m$, where $\deg$ denotes the unweighted degree.

For the number of records, note that each iteration of the while loop consumes at least one record and creates only one.
The number of records returned at any fixed depth is therefore at most the number created by Line~\ref{line:multiflow-remove} and by $\textsc{Decompose}$ throughout the recursion, which is $O(m\log |U|)$ by \Cref{lma:flowDecomp}.
\end{proof}

\end{document}